%% file: main.tex
\documentclass[lettersize,journal]{IEEEtran}

\input{preamble}

\begin{document}
\bstctlcite{IEEEexample:BSTcontrol} %
\title{MiLAC Precoding with Multi-Level Power Constraints and Circuit Awareness}

\author{Pinjun~Zheng,~\IEEEmembership{Member,~IEEE}, Yuchen~Zhang,~\IEEEmembership{Member,~IEEE} \vspace{-2em}

\thanks{P. Zheng is with the School of Engineering, The University of British Columbia, Kelowna, BC V1V 1V7, Canada (e-mail: pinjun.zheng@ubc.ca). Y. Zhang is with the Computer, Electrical and Mathematical Sciences and Engineering Division, King Abdullah University of Science and Technology, Thuwal 23955-6900, Saudi Arabia (e-mail: yuchen.zhang@kaust.edu.sa). All findings and opinions expressed in this paper are solely those of the authors and do not necessarily reflect the views of their employers.} 
}

\maketitle

\begin{abstract}
Microwave linear analog computers (MiLACs) have emerged as a promising approach for analog-domain signal processing and are attractive for multiuser communication precoding. Unlike conventional wireless systems that realize analog precoding using radio-frequency phase shifters or switches, MiLACs can potentially provide more flexible analog processing through reconfigurable multiport microwave networks. Nevertheless, their capabilities and limitations under realistic hardware constraints remain underexplored. To address this gap, this paper studies a MiLAC-based multiuser communication system under practical per-radio frequency chain and per-antenna power constraints while considering the circuit realizability of the underlying MiLAC components. We first develop two optimization algorithms for designing the MiLAC precoder under these constraints for both fully connected and partially connected architectures. Next, based on a series-parallel LC circuit model, we analyze the mapping from the optimized precoder to the tunable circuit parameters. Our analysis reveals an ill-conditioning issue in this mapping, where designed precoders may correspond to unrealizable circuit configurations. To address this problem, a column-phase refinement method is proposed. Furthermore, the impact of finite-resolution circuit tuning is investigated. Overall, the developed algorithms and revealed insights contribute toward the understanding and practical implementation of MiLAC-based precoding in multiuser communications.
\end{abstract}

\section{Introduction}

Analog computers have a century-long history as a precursor to digital computers. %
Although digital computing has become dominant today because of its programmability, precision, and robustness, analog computing has also witnessed a notable resurgence in recent years across various areas, including electromagnetics~\cite{Udayanga2019Continuous}, scientific computing~\cite{Wang2026Memory}, and signal processing~\cite{Zhong2022Memristor}, largely motivated by its potential advantages in processing speed and energy efficiency. In the microwave regime, the recent revisit of analog computing has led to the emergence of the \ac{MiLAC}, which leverages microwave propagation, interference, and scattering in engineered networks to perform signal processing~\cite{Nerini2025Analog,Nerini2025Gigantic,Nerini2026MIMO}.

The growing interest in \ac{MiLAC} nowadays mainly stems from the need for more hardware-efficient and faster signal processing in \ac{MIMO} communication systems. For instance, key operations such as matrix inversion can be performed directly through wave propagation within a reconfigurable microwave network without digital computation. This paradigm, if properly designed and realized, can in theory achieve much lower latency and complexity compared to digital processing~\cite{Nerini2025Analog}. In particular, \ac{MiLAC} is attractive for implementing analog precoding and combining in \ac{MIMO} communications, as initially reported in~\cite{Nerini2025Gigantic,Nerini2026MIMO,Wu2026Microwave}. 

In modern \ac{MIMO} transceivers, precoding and combining are central to achieving high spectral efficiency and reliable spatial multiplexing~\cite{Heath2016Overview}. Depending on the architecture, they may be implemented in the digital, analog, electromagnetic, or hybrid domains~\cite{Ayach2014Spatially,Heath2026Tri,Zheng2026Tri}. Analog precoding is a key enabler for large-scale \ac{MIMO} deployment, as it conducts a linear mapping from a small number of costly \ac{RFC} outputs to a much larger antenna array. This mapping is typically implemented through \ac{RF} phase-shifting networks~\cite{Molisch2017Hybrid}. While widely used, such architectures are inherently limited to phase-only control and thus offer restricted analog transformation capability. \ac{MiLAC} represents a different design direction, in which a reconfigurable multiport passive network is used so that its transfer function acts as the precoder~\cite{Nerini2025Gigantic,Nerini2026MIMO}. Recent studies indicate that, by tuning the reconfigurable \ac{RF} components within the network, \ac{MiLAC} may provide a broader analog design space than conventional phase-shifter-based front ends~\cite{Nerini2026MIMO,Wu2026Microwave}.

Existing studies on \ac{MiLAC}-based precoding have been developed using multiport microwave network theory~\cite{Pozar2011Microwave}, which provides an important starting point for studying communication-oriented \ac{MiLAC} design. While these works offer neat insights, whether and under what conditions the assumed flexibility translates into tangible communication gains still requires careful investigation under realistic hardware constraints. We notice that several practical issues remain largely overlooked. First, most existing works focus on designing \ac{MiLAC} precoders (i.e., transfer functions) without accounting for the circuit implementation and realizability of the underlying reconfigurable admittances or impedances~\cite{Nerini2025Gigantic,Nerini2026MIMO,Wu2026Microwave,Fang2026performance,Zhang2026quantization,Peng2026Hybrid}. As will become clear later, the mapping from the desired precoder to the tunable circuit parameters can be ill-conditioned, meaning that many designed \ac{MiLAC} precoders, even if bounded, may correspond to prohibitively large admittances that are not realizable by practical circuits. This problem has not been fully characterized or solved. Second, the vast majority of existing works on \ac{MiLAC}-based precoding, if not all, adopt a simplified sum-power constraint. In practical \ac{MIMO} \acp{BS}, however, each \ac{RFC} and each antenna is subject to its own power limit~\cite{Lopez2022Hybrid,Nam2020Compact}. Neglecting these constraints may lead to precoding solutions that are infeasible for real-world hardware and can consequently misrepresent performance.

Motivated by these unaddressed challenges, this paper studies a \ac{MiLAC}-based multiuser downlink precoding problem considering a detailed circuit model and incorporating both per-\ac{RFC} and per-antenna power constraints. This work not only formulates and solves the sum-rate maximization problem under these practical constraints, but also provides new insights into the capability and limitations of \ac{MiLAC} in multiuser communications in a more realistic manner. Specifically, the contributions of this paper are summarized as follows:
\begin{itemize}
	\item We formulate and solve the sum-rate maximization problem for the \ac{MiLAC}-based multiuser downlink precoding under per-\ac{RFC} and per-antenna power constraints. We consider both fully connected and partially connected \ac{MiLAC} architectures, which lead to different problem formulations and solutions. The developed algorithms are based on the \ac{WMMSE} framework, which iteratively optimizes the \ac{MiLAC} precoding matrix and power allocation vector. {Under exact block updates, the achieved sum-rate is non-decreasing and converges to a finite limit.}
	
	\item {We incorporate circuit awareness into the optimized \ac{MiLAC} precoders by adopting a series-parallel circuit model with a tunable capacitor to realize each reconfigurable admittance and by examining the mapping from the \ac{MiLAC} precoder to the tunable capacitance values.} We reveal an ill-conditioning phenomenon in this mapping, showing that many designed \ac{MiLAC} precoders, even when bounded, may require prohibitively large capacitance values that are beyond practical tuning ranges.
	
		\item We propose a simple yet effective method that introduces a set of optimized phase rotations to the columns of the precoding matrix, which preserves the sum-rate objective and constraints while mitigating the ill-conditioning of the precoder-to-admittance mapping. Compared with direct mapping, which occasionally violates circuit realizability, the proposed method can effectively identify a circuit configuration within the limited tuning range that best matches the optimized \ac{MiLAC} precoder. 
	
	\item We evaluate the proposed algorithms and the practical performance of \ac{MiLAC} by comparing them with several benchmark alternatives. %
		The results provide new insights into the practical capabilities and limitations of \ac{MiLAC} beyond what has been reported in the literature.
\end{itemize}

The remainder of this paper is organized as follows. Section~\ref{sec:SysM} introduces the system model. Section~\ref{sec:optform} formulates the \ac{MiLAC} precoder optimization problem, while the solutions for the fully connected and partially connected architectures are developed in Section~\ref{sec:Sol11} and Section~\ref{sec:Sol12}, respectively. Section~\ref{sec:Quant} discusses the circuit-level realizability of the designed precoders. Simulation results are presented in Section~\ref{sec:sims}, followed by the conclusions in Section~\ref{sec:conc}.

\section{System Model}~\label{sec:SysM}

\begin{figure*}[t]
  \centering
  \includegraphics[width=0.84\linewidth]{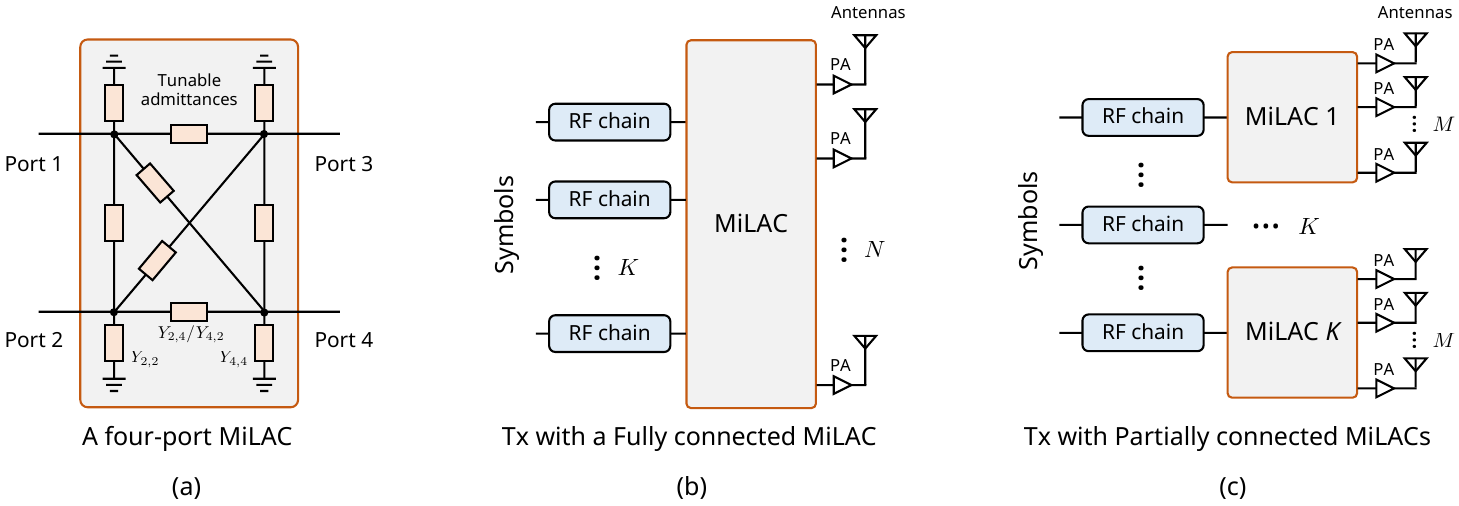}
  \vspace{-0.5em}
  \caption{
Illustration of the MiLAC-aided transmitter. (a) A four-port MiLAC processing network. (b) A multi-stream transmitter equipped with a fully connected MiLAC. (c) A multi-stream transmitter equipped with a partially connected MiLAC using a one-stream-per-subarray architecture. }
  \label{fig_system}
  \vspace{-0.7em}
\end{figure*}

We consider a multiuser downlink communication system, where a \ac{BS} serves $K$ single-antenna users simultaneously. The \ac{BS} is equipped with a \ac{MiLAC} that converts the signal from $K$ \acp{RFC} to $N$ antennas.  In what follows, we first introduce the MiLAC model and then present the signal model.

\subsection{MiLAC Model}\label{sec:milacM}
The \ac{MiLAC} is a microwave network consisting of a set of tunable \ac{RF} admittances or impedances, which can be configured to implement a desired transformation to the signal in the analog domain~\cite{Nerini2025Analog,Nerini2025Gigantic}. Figure~\ref{fig_system}(a) demonstrates a fully connected four-port \ac{MiLAC}, where any two ports $i$ and $j$ are connected through a reconfigurable admittance $Y_{i,j}$ (which equals $Y_{j,i}$), and each port $i$ is connected to the ground through a reconfigurable admittance $Y_{i,i}$. %
{Let $P$ denote the number of MiLAC ports. For $i,j\in\{1,\ldots,P\}$, the entries of its admittance matrix $\Ym\in\mathbb{C}^{P\times P}$ are~\cite{Nerini2025Analog}}
\begin{equation}
	[\Ym]_{i,j} = \begin{cases}
		-Y_{i,j}, & i\neq j\\
		\sum_{p=1}^P Y_{p,j}, & i=j
	\end{cases}.
\end{equation}
A carefully designed circuit unit is generally required to implement each $Y_{i,j}$, as will be discussed in Section~\ref{sec:Quant}. 

Integrating \ac{MiLAC} into multi-stream transmitters is a promising direction that recently emerged~\cite{Nerini2025Gigantic,Wu2026Microwave}. Specifically, the \ac{RF} signals from the $K$ \acp{RFC} can be fed into a \ac{MiLAC} to perform analog precoding, whose outputs are then directed to the $N$ antennas. Conventionally, such analog precoding relies on an \ac{RF} phase-shifting network~\cite{Heath2016Overview}, whereas recent studies suggest that \ac{MiLAC} can realize more effective transformations beyond phase shifting~\cite{Wu2026Microwave,Fang2026performance,Zhang2026quantization,Peng2026Hybrid}. 
{For the transmitter considered here, $P=K+N$.} The first $K$ ports are the input ports connected to the \acp{RFC}, while the remaining $N$ ports are the output ports connected to the antennas.

{Define $\Fm\in\mathbb{C}^{N\times K}$ as the input-output voltage response (or transfer function) of the \ac{MiLAC}. As will become clear in Section~\ref{sec:SM}, this matrix maps the outputs of the $K$ \acp{RFC} to the $N$ antennas and thus serves exactly as the analog precoding matrix in the communication model.\footnote{In microwave network theory, \ac{RF} signals are typically modeled as voltage waves. Thus, the input-output voltage response can be directly interpreted as the analog precoding matrix~\cite{Shen2022Modeling,Nerini2025Gigantic}.} In this paper, the terms MiLAC response matrix, transfer function, and precoding matrix all refer to $\Fm$.} If the admittance matrix of this $(K+N)$-port \ac{MiLAC} is $\Ym\in\mathbb{C}^{(K+N)\times (K+N)}$, $\mathbf{F}$ is given by~\cite{Nerini2025Analog} 
\begin{equation}
	\mathbf{F} = \big[(\mathbf{I} + Z_0\Ym)^{-1}\big]_{K+1:K+N,1:K},
\end{equation}
where $Z_0=\unit[50]{\Omega}$ is the characteristic impedance. {All MiLAC ports are defined with respect to the same reference impedance $Z_0$, and no additional impedance-matching network is separately optimized in this paper. Related insights on the tradeoff between impedance matching and precoding flexibility under a general impedance-matching model can be found in~\cite{Xiong2026Microwave}.}

\begin{remark}\label{rmk1}
	A multiport microwave network can be equivalently characterized by a scattering matrix $\Sm\in\mathbb{C}^{(K+N)\times (K+N)}$, which is related to $\Ym$ as $\Ym = \frac{1}{Z_0}(\mathbf{I}-\Sm)(\mathbf{I}+\Sm)^{-1}$ and $\Sm = (\mathbf{I}+Z_0\Ym)^{-1}(\mathbf{I}-Z_0\Ym)$. Using scattering matrix $\Sm$, the precoding matrix of the \ac{MiLAC} can be expressed as~\cite{Nerini2026MIMO}
	\begin{equation}
		\Fm = \frac{1}{2}[\Sm]_{K+1:K+N,1:K}.
	\end{equation}
The scattering matrix $\Sm$ characterizes the relationship between the incident and reflected voltage waves at the ports of the \ac{MiLAC}, and is more tractable for the analysis and optimization of microwave networks~\cite{Shen2022Modeling,Zheng2024Mutual,Stutz-Tirri2025Efficient,Zheng2026Mutual}. An alternative characterization beyond $\Ym$ and $\Sm$ is impedance matrix $\Zm$~\cite{Gradoni2021End,Mezghani2024Reincorporating,Zheng2024MutualCoupling}, which is not discussed in this paper for brevity. For more information, see, e.g.,~\cite{Pozar2011Microwave,Nerini2024Universal}. %
\end{remark}

\subsubsection{Lossless and Reciprocal \ac{MiLAC}}
Assuming a \emph{lossless} and \emph{reciprocal} \ac{MiLAC}, the scattering matrix $\Sm$ is unitary and symmetric, i.e., $\Sm^\HH\Sm = \mathbf{I}$ and $\Sm = \Sm^\TT$. According to Proposition~1 in~\cite{Wu2026Microwave}, this equals the following condition:
\begin{equation}\label{eq:sn}
	\|\mathbf{F}\|_2 \leq \frac{1}{2},
\end{equation}
where $\|\cdot\|_2$ denotes the spectral norm of a matrix or the $\ell_2$-norm of a vector.

\subsubsection{Fully and Partially Connected MiLAC}
A straightforward way to implement a \ac{MiLAC}-aided transmitter is to use a fully connected \ac{MiLAC} architecture, as shown in Fig.~\ref{fig_system}(b), where any two ports (i.e., \acp{RFC} and antennas) are connected through a reconfigurable admittance. This is not practically necessary. In particular, implementing fully connected \ac{MiLAC} in large-scale \ac{MIMO} systems is prohibitively costly. A more practical approach is to adopt a partially connected architecture. As illustrated in Fig.~\ref{fig_system}(c), we consider a one-stream-per-subarray structure, which is commonly used in practical communication systems~\cite{Chung2020Millimeter,Song2020Fully}. In this architecture, each \ac{RFC} is associated with a sub-\ac{MiLAC} that processes and directs signals to a subset of antennas, forming an array of subarrays~\cite{Lin2016Terahertz,Zheng2024Coverage}. Denoting the precoder of the $k^\text{th}$ sub-\ac{MiLAC} as $\fv_k \in \mathbb{C}^{M}$, the overall \ac{MiLAC} precoding matrix is given by
\begin{equation}
	\Fm = \mathrm{blkdiag}\{\fv_1,\fv_2,\dots,\fv_K\}.
\end{equation}
Each lossless and reciprocal sub-\ac{MiLAC} is constrained as 
\begin{equation}\label{eq:sn_fk}
	\|\fv_k\|_2 \leq \frac{1}{2},\quad \forall k.
\end{equation}

\begin{remark}
	Different precoding structures and constraints are observed under fully and partially connected architectures, which leads to different problem formulations and solutions, as will be detailed in Section~\ref{sec:Sol11} and Section~\ref{sec:Sol12} separately.
\end{remark}

\begin{remark}
	{Compared with the conventional fully connected hybrid architecture, which uses $NK$ analog phase shifters together with a power-splitting/combining network, the MiLAC architectures may incur higher hardware complexity because they require more tunable analog components. Table~\ref{tab:hw_complexity} compares the numbers of reconfigurable components required by the fully connected MiLAC, the partially connected MiLAC, and the fully connected hybrid benchmark using phase shifters. The fully connected MiLAC imposes the highest hardware burden, whereas the partially connected architecture mitigates it by decomposing the overall network into $K$ smaller sub-MiLACs. More sophisticated topologies can further reduce the required tunable components, e.g., the stem-connected architecture~\cite{Zhang2026Beamforming}, which is not discussed in this paper.}
\end{remark}

\begin{table}[t]
	\caption{{Comparison of tunable hardware complexity ($M=N/K$).}}
	\label{tab:hw_complexity}
	\vspace{-0.5em}
	\centering
	\setlength{\tabcolsep}{3pt}
	\renewcommand{\arraystretch}{1.5}
	\resizebox{\columnwidth}{!}{%
	\begin{tabular}{lccc}
		\toprule
		Architecture & Branch-count law & Scaling law & Tunable analog hardware \\
		\midrule
		FC MiLAC & $\frac{(N+K)(N+K+1)}{2}$ & $\mathcal{O}((N+K)^2)$ & Reconfigurable admittances \\
		PC MiLAC & $\frac{K(M+1)(M+2)}{2}$ & $\mathcal{O}(KM^2)$ & Reconfigurable admittances \\
		FC Hybrid & $NK$ & $\mathcal{O}(NK)$ & Analog phase shifters + splitting/combining network \\
		\bottomrule
	\end{tabular}}
	\vspace{-1em}
\end{table}

\subsection{Signal Model}\label{sec:SM}
Let $s_k\in\mathbb{C}$ denote the symbol for the $k^\text{th}$ user and concatenate all symbols into a vector $\mathbf{s}\triangleq[s_1,s_2,\ldots,s_K]^\TT\in\mathbb{C}^{K}$. We assume that $\mathbb{E}[\mathbf{s}\mathbf{s}^\HH]=\mathbf{I}$. Further, we define the power allocation vector as $\pv = [p_1,p_2,\ldots,p_K]^\TT$, where $p_k$ denotes the transmit power allocated to the $k^\text{th}$ user (i.e., the $k^\text{th}$ \ac{RFC}). To focus on the \ac{MiLAC} in the analog domain, we do not assume any digital precoding. Hence, the signal output by the $K$ \acp{RFC} can be expressed as $\mathbf{x}_\mathsf{RFC}=\mathrm{diag}({\pv}^\frac{1}{2})\mathbf{s}\in\mathbb{C}^{K}$, where $\pv^{\frac{1}{2}}$ is the element-wise square root of $\pv$. The signal $\mathbf{x}_\mathsf{RFC}$ is then processed by the \ac{MiLAC} through the precoding matrix $\mathbf{F}$ and fed into the $N$ antennas. Thus, the signal transmitted can be expressed as $\mathbf{x}_\mathsf{ANT}=\mathbf{F}\mathbf{x}_\mathsf{RFC}=\Fm\mathrm{diag}(\pv^{\frac{1}{2}})\mathbf{s}\in\mathbb{C}^{N}$.

\subsubsection{Per-RFC and Per-Antenna Power Constraints}
While a large body of existing literature in \ac{MIMO} communications adopts a simplified sum-power constraint%
, practical systems are inherently subject to per-\ac{RFC} and per-antenna constraints. Specifically, each \ac{RFC} and antenna has its own maximum output power limit~\cite{Lopez2022Hybrid,Nam2020Compact}, which bounds the signal power individually. To capture these limitations, we consider the following per-\ac{RFC} and per-antenna power constraints.

\begin{itemize}
\item \textbf{Per-RFC Power Constraints:} Let $P_{k}^{\mathsf{RFC}}$ denote the maximum output power of the $k^\text{th}$ \ac{RFC}. The per-\ac{RFC} power constraint limits each entry of $\pv$ as
\begin{equation}
	0 \leq p_k \leq P_{k}^{\mathsf{RFC}}, \quad \forall k=1,2,\ldots,K.
\end{equation}
\item \textbf{Per-Antenna Power Constraints:} Let $P_{n}^{\mathsf{ANT}}$ denote the maximum output power of the $n^\text{th}$ antenna. We partition $\Fm=[\uv_1,\uv_2,\ldots,\uv_N]^\HH$, where $\uv_n^\HH\in\mathbb{C}^{1\times K}$ (i.e., the $n^\text{th}$ row of $\Fm$) is the beamforming vector for the $n^\text{th}$ antenna. The per-antenna power constraint can be described as
\begin{equation}
	\|\uv_n\odot\pv^{\frac{1}{2}}\|_2^2 \leq P_{n}^{\mathsf{ANT}}, \quad \forall n=1,2,\ldots,N,
\end{equation}
where $\odot$ denotes the element-wise product.
\end{itemize}

\subsubsection{System Sum-Rate}
Let $\hv_k\in\mathbb{C}^{N}$ denote the channel vector from the \ac{BS} to the $k^\text{th}$ user. The received signal at the $k^\text{th}$ user can thus be expressed as
\begin{equation}
	y_k = \hv_k^\HH\mathbf{x}_\mathsf{ANT} + n_k = \hv_k^\HH\Fm\mathrm{diag}(\pv^{\frac{1}{2}})\mathbf{s} + n_k,
\end{equation}
where $n_k\sim\mathcal{CN}(0,\sigma_k^2)$ is the additive white Gaussian noise at the $k^\text{th}$ user. Further partition $\Fm=[\vv_1,\vv_2,\ldots,\vv_K]$, where $\vv_k\in\mathbb{C}^{N}$ (i.e., the $k^\text{th}$ column of $\Fm$) is the beamforming vector for the $k^\text{th}$ user. Then, in a mutual interference scenario, the system sum-rate can be calculated as~\cite{Wu2026Microwave,Sohrabi2016Hybrid}
\begin{equation}\label{eq:defiR}
	R = \sum_{k=1}^K \log_2\bigg(1 + \frac{p_k|\hv_k^\HH\vv_k|^2}{\sum_{i\neq k} p_i|\hv_k^\HH\vv_i|^2 + \sigma_k^2}\bigg).
\end{equation}

\subsection{Analysis Pipeline}

This paper aims to understand the capability of \ac{MiLAC} in multiuser wireless communications under practical hardware constraints. The system sum-rate is adopted as the performance metric. To reveal the best  performance that \ac{MiLAC} can achieve, however, it is necessary to optimize the sum-rate under the aforementioned constraints, which is a nontrivial problem without off-the-shelf solutions. Therefore, the remaining sections proceed according to the pipeline outlined below.

\subsubsection{Developing A MiLAC Optimizer Under Practical Hardware Constraints}

The goal of this optimizer is to determine the optimal set of admittance values $\{Y_{i,j}\}$ in the \ac{MiLAC}, together with a power allocation vector $\pv$, to maximize the system sum-rate under per-\ac{RFC} and per-antenna power constraints. This task is challenging in a multiuser setting due to both the highly coupled sum-rate objective and the intractable mapping between the admittances $\{Y_{i,j}\}$ and the precoder $\Fm$, as described in Section~\ref{sec:milacM}. To address these challenges, we adopt a two-stage approach consisting of the following steps:
\begin{enumerate}
	\item[A.] \emph{Joint optimizing the \ac{MiLAC} precoding matrix $\Fm$ and the power allocation vector $\pv$ under per-\ac{RFC} and per-antenna power constraints.} The problem is formulated in Section~\ref{sec:optform}, and the corresponding solution algorithms are developed in Sections~\ref{sec:Sol11} and~\ref{sec:Sol12}.
	\item[B.] \emph{Mapping the optimized precoding matrix $\Fm$ to the admittances $\{Y_{i,j}\}$.} %
	This is detailed in Section~\ref{sec:Quant}.
\end{enumerate}

\subsubsection{Evaluating the Practical Performance of MiLAC}
Based on the developed \ac{MiLAC} optimizer and circuit configuration mapping method, we evaluate the sum-rate performance of the \ac{MiLAC}-aided transmitter and compare it with several alternative architectures, such as hybrid digital-analog architectures~\cite{Sohrabi2016Hybrid}. These evaluations are presented in Section~\ref{sec:sims}.

\section{Optimization Problem Formulation}\label{sec:optform}

This section formulates the problem for jointly optimizing the \ac{MiLAC} precoding matrix $\Fm$ and the power allocation vector $\pv$ under per-\ac{RFC} and per-antenna power constraints.
The problem is formulated differently under fully and partially connected \ac{MiLAC} architectures, as detailed below. 

\subsection{Fully Connected Architecture}
 Under the fully connected architecture, this optimization problem can be formulated as
\begin{subequations}\label{eq:problem}
\begin{align}
	\max_{\Fm,\pv} \quad & \sum_{k=1}^K \log_2\bigg(1 + \frac{p_k|\hv_k^\HH\vv_k|^2}{\sum_{i\neq k} p_i|\hv_k^\HH\vv_i|^2 + \sigma_k^2}\bigg) \label{eq:obj_ori}\\
	\mathrm{s.t.} \quad & 0 \leq p_k \leq P_{k}^{\mathsf{RFC}}, \quad \forall k, \label{eq:pow_cons_ori}\\
	& \|\uv_n\odot\pv^{\frac{1}{2}}\|_2^2 \leq P_{n}^{\mathsf{ANT}}, \quad \forall n, \label{eq:ant_cons_ori}\\
	& \|\mathbf{F}\|_2 \leq 1/2. \label{eq:sn_cons_ori}
\end{align}
\end{subequations}
Here, \eqref{eq:pow_cons_ori} represents the per-\ac{RFC} power constraints, \eqref{eq:ant_cons_ori} describes the per-antenna power constraints, and~\eqref{eq:sn_cons_ori} enforces the lossless and reciprocal constraints of the fully connected \ac{MiLAC} as presented in~\eqref{eq:sn}.

\subsection{Partially Connected Architecture}
Under the partially connected architecture, the channel can be partitioned as \(\hv_k = \big[\hv_k^\TT[1], \hv_k^\TT[2], \ldots, \hv_k^\TT[K]\big]^\TT\), where \(\hv_k[j] \in \mathbb{C}^{M}\) denotes the channel vector from the $j^\text{th}$ subarray to the $k^\text{th}$ user. Then, the optimization problem can be formulated as
\begin{subequations}\label{eq:problem_part}
\begin{align}
	\max_{\{\fv_k\},\pv} \quad & \sum_{k=1}^K \log_2\bigg(1 + \frac{p_k|\hv_k^\HH[k]\fv_k|^2}{\sum_{i\neq k} p_i|\hv_k^\HH[i]\fv_i|^2 + \sigma_k^2}\bigg) \\
	\mathrm{s.t.} \ \quad & 0 \leq p_k \leq P_{k}^{\mathsf{RFC}}, \quad \forall k,\label{eq:pow_cons_par} \\
	& p_k|[\fv_k]_i|^2 \leq P_{(k-1)M+i}^{\mathsf{ANT}}, \quad \forall k,i, \label{eq:ant_cons_par}\\
	& \|\fv_k\|_2 \leq 1/2, \quad \forall k. \label{eq:sn_cons_par}
\end{align}
\end{subequations}
Here, \eqref{eq:pow_cons_par} represents the per-\ac{RFC} power constraints, \eqref{eq:ant_cons_par} describes the per-antenna power constraints, and~\eqref{eq:sn_cons_par} enforces the lossless and reciprocal constraints of each sub-\ac{MiLAC} as presented in~\eqref{eq:sn_fk}.

Both Problems~\eqref{eq:problem} and~\eqref{eq:problem_part} are nonconvex. We therefore develop two iterative algorithms {whose objective values converge under exact block updates}, as detailed in the following Section~\ref{sec:Sol11} and Section~\ref{sec:Sol12}.

\section{An Iterative Algorithm For Solving~\eqref{eq:problem}}\label{sec:Sol11}

This section focuses on solving Problem~\eqref{eq:problem}. A well-established approach to tackle the sum-rate maximization problem in multiuser communications is to leverage the equivalence between the sum-rate maximization and the \ac{WMMSE} minimization~\cite{Christensen2008Weighted,Shi2011Iteratively,Zhao2023Rethinking}. The principle of this approach is summarized in the following Lemma~\ref{lemma:WMMSE}.
\begin{lemma}[Lemma~1 in~\cite{Zhao2023Rethinking}]~\label{lemma:WMMSE}
	Given any $a\in\mathbb{C}$ and $b\in\mathbb{R}_+$, the following equality holds:
	\begin{multline}
		\ln\Big(1+\frac{|a|^2}{b}\Big)  = \max_{\omega\in\mathbb{R}_+,u\in\mathbb{C}} \ln \omega \\ - \omega\big(1 + |u|^2(|a|^2+b) - 2\mathrm{Re}\{u^*a\}\big) + 1.
	\end{multline}
	The optimal $u$ and $\omega$ that achieve the maximum are given by $u^\mathsf{opt}=a/(|a|^2+b)$ and $\omega^\mathsf{opt}=1/(1-(u^\mathsf{opt})^*a)$.
\end{lemma}
\begin{proof}
	The proof can be found in~\cite{Christensen2008Weighted,Shi2011Iteratively,Zhao2023Rethinking}.
\end{proof}

Based on Lemma~\ref{lemma:WMMSE}, we perform the substitution $a \leftarrow \sqrt{p_k}\hv_k^\HH\vv_k$ and $b \leftarrow \sum_{i\neq k} p_i|\hv_k^\HH\vv_i|^2 + \sigma_k^2$ for each user $k$, which transforms Problem~\eqref{eq:problem} into the following equivalent optimization problem:
\begin{align}
	\max_{\Fm,\pv, \{\omega_k,u_k\}}&  \sum_{k=1}^K \ln\omega_k - \omega_k\Big(1 + |u_k|^2\Big(\sum_{i=1}^K p_i|\hv_k^\HH\vv_i|^2 + \sigma_k^2\Big) \notag \\
	&\qquad\qquad\qquad\qquad  - 2\mathrm{Re}\{\sqrt{p_k}u_k^*\hv_k^\HH\vv_k\}\Big) \label{eq:WMMSE}\\
	\mathrm{s.t.} \ \quad & \eqref{eq:pow_cons_ori},\ \eqref{eq:ant_cons_ori},\ \eqref{eq:sn_cons_ori}.\notag
\end{align}
While the problem is still nonconvex, it can be efficiently solved by a \ac{BCD} algorithm, which iteratively optimizes one block of variables while keeping the others fixed. Specifically, we optimize $\{\omega_k,u_k\}$, $\pv$, and $\Fm$ in an alternating manner, which leads to three subproblems in each iteration, as detailed in the following.

\subsection{Optimizing Auxiliary Variables $\{\omega_k,u_k\}$}
When $\Fm$ and $\pv$ are fixed, the optimal $\{\omega_k,u_k\}$ can be obtained in closed form based on Lemma~\ref{lemma:WMMSE} as follows:
\begin{align}
	u_k^\mathsf{opt} &= \frac{\sqrt{p_k}\hv_k^\HH\vv_k}{\sum_{i=1}^K p_i|\hv_k^\HH\vv_i|^2 + \sigma_k^2},\quad \forall k, \label{eq:uk}\\
	\omega_k^\mathsf{opt} &= \frac{1}{1-\sqrt{p_k}(u_k^\mathsf{opt})^*\hv_k^\HH\vv_k}, \quad \forall k. \label{eq:ok}
\end{align}
These can be computed in parallel for all users.

\subsection{Optimizing the Power Allocation Vector $\pv$}
Next, we consider the optimization of $\pv$ given $\Fm$ and $\{\omega_k,u_k\}$. Expanding the per-antenna constraint~\eqref{eq:ant_cons_ori} yields
\begin{equation}
	\|\uv_n\odot\pv^{\frac{1}{2}}\|_2^2 = \sum_{k=1}^K |[\Fm]_{n,k}|^2 p_k, \quad \forall n.
\end{equation} 
Hence, the power allocation subproblem can be written as
\begin{subequations}\label{eq:pow_opt}
\begin{align}
	\min_{\pv} \quad & \sum_{k=1}^K d_k p_k - c_k \sqrt{p_k} \label{eq:pow_obj}\\
	\mathrm{s.t.} \quad & 0 \leq p_k \leq P_{k}^{\mathsf{RFC}}, \quad \forall k, \label{eq:pow_box}\\
	& \sum_{k=1}^K |[\Fm]_{n,k}|^2 p_k \leq P_{n}^{\mathsf{ANT}}, \quad \forall n, \label{eq:pow_ant}
\end{align}
\end{subequations}
where $c_k \!\triangleq\! 2\omega_k\mathrm{Re}\{u_k^*\hv_k^\HH\vv_k\}$, and $d_k \!\triangleq\! \sum_{i=1}^K \omega_i|u_i|^2 |\hv_i^\HH\vv_k|^2$.

Since the objective~\eqref{eq:pow_obj} is convex in $\pv$ and the constraints are affine, it is a convex optimization problem and can be globally solved by generic convex solvers such as CVXPY~\cite{Diamond2016CVXPY}. However, since this subproblem must be repeatedly solved inside the outer \ac{BCD} loop, we propose a more efficient method based on the Lagrangian duality that exploits the structure of this problem, which is empirically faster than generic solvers. %

Note that with $P_k^{\mathsf{RFC}}>0$ and $P_n^{\mathsf{ANT}}>0$, there must exist a sufficiently small $\epsilon>0$ such that $\pv=\epsilon\mathbf{1}$ strictly satisfies all the constraints in~\eqref{eq:pow_opt}. Hence, \emph{Slater's condition} holds and \emph{strong duality} follows~\cite{boyd2004convex}. We introduce the dual variables associated with the per-antenna constraints~\eqref{eq:pow_ant} as $\lambda_n \geq 0$, $\forall n$, and collect them into $\lambdav=[\lambda_1,\lambda_2,\ldots,\lambda_N]^\TT$. The partial Lagrangian of Problem~\eqref{eq:pow_opt} for the per-antenna constraints is
\begin{equation}\label{eq:pow_lag}
	\mathcal{L}(\pv,\lambdav)=\sum_{k=1}^K \Big(\theta_k(\lambdav)\,p_k - c_k \sqrt{p_k}\Big) - \sum_{n=1}^N \lambda_n P_n^{\mathsf{ANT}},
\end{equation}
where $\theta_k(\lambdav) \triangleq d_k + \sum_{n=1}^N \lambda_n |[\Fm]_{n,k}|^2$. 
The dual function is then given by
\begin{equation}\label{eq:pow_dual}
	g(\lambdav)= \sum_{k=1}^K \min_{0\leq p_k \leq P_k^{\mathsf{RFC}}}\Big( \theta_k(\lambdav)\,p_k - c_k \sqrt{p_k}\Big) - \sum_{n=1}^N \lambda_n P_n^{\mathsf{ANT}},
\end{equation}
and the corresponding dual problem is
\begin{equation}\label{eq:pow_dual_problem}
	\max_{\lambdav \succeq \zerov}\quad g(\lambdav).
\end{equation}

The optimal $\pv$ can be obtained by first solving the dual problem~\eqref{eq:pow_dual_problem} and then calculating the primal solution that minimizes the Lagrangian with the optimal dual variables. This is because, with strong duality, $\pv^\mathsf{opt}$ minimizes $\mathcal{L}(\pv,\lambdav^\mathsf{opt})$, where $\lambdav^\mathsf{opt}$ is the optimal solution to~\eqref{eq:pow_dual_problem}. To find this $\lambdav^\mathsf{opt}$, we can solve the dual problem iteratively, where the primal minimizer $\pv^\mathsf{opt}(\lambdav)$ in~\eqref{eq:pkopt} is evaluated at each dual iterate, as detailed below.

\subsubsection{Primal Update}
For any given dual variable vector $\lambdav$, the primal minimizer of the Lagrangian is obtained by solving
\begin{equation}
	\min_{0\leq p_k \leq P_k^{\mathsf{RFC}}} \theta_k(\lambdav)\,p_k - c_k \sqrt{p_k}, \quad \forall k.
\end{equation}
Since this problem is separable across the users, the optimal $p_k$ can be obtained independently. Moreover, a closed-form solution exists over the interval $[0,P_k^{\mathsf{RFC}}]$. Given that $\theta_k(\lambdav)\geq 0$ is always true, the optimal $p_k$ is given by
\begin{equation}\label{eq:pkopt}
	p_k^\mathsf{opt}(\lambdav)=
	\begin{cases}
		0, & c_k \leq 0,\\
		\min\left\{P_k^{\mathsf{RFC}}, \dfrac{c_k^2}{4\theta_k^2(\lambdav)}\right\}, & c_k>0,\ \theta_k(\lambdav)>0,\\
		P_k^{\mathsf{RFC}}, & c_k>0,\ \theta_k(\lambdav)=0.
	\end{cases}
\end{equation}
Therefore, for any $\lambdav$, the primal optimum corresponding to the dual function evaluation is given by $\pv^\mathsf{opt}(\lambdav)=[p_1^\mathsf{opt}(\lambdav),\ldots,p_K^\mathsf{opt}(\lambdav)]^\TT$.

\subsubsection{Dual Update}
The dual variable vector $\lambdav^\mathsf{opt}$ is then obtained by solving the dual problem~\eqref{eq:pow_dual_problem}. This problem can be solved by a projected supergradient ascent method. Let $t$ denote the iteration index. Specifically, at the current dual iterate $\lambdav^{(t)}$, we first evaluate the primal minimizer $\pv^\mathsf{opt}(\lambdav^{(t)})$ from~\eqref{eq:pkopt}. Based on this, a supergradient of $g(\lambdav)$ with respect to $\lambda_n$ is given by $\sum_{k=1}^K |[\Fm]_{n,k}|^2p_k^\mathsf{opt}(\lambdav^{(t)})-P_n^{\mathsf{ANT}}$, and the dual iterate is updated as
\begin{equation}\label{eq:lambda_update}
	\lambda_n^{(t+1)}=\Big[\lambda_n^{(t)} + \eta_t\Big(\sum_{k=1}^K |[\Fm]_{n,k}|^2p_k^\mathsf{opt}(\lambdav^{(t)}) - P_n^{\mathsf{ANT}}\Big)\Big]_+, \ \forall n,
\end{equation}
where $[x]_+\triangleq \max\{x,0\}$, $\eta_t>0$ denotes the step size. Note that $g(\lambdav)$ is concave in $\lambdav$ since it is a pointwise minimum of affine functions~\cite{boyd2004convex}. Therefore, the projected supergradient ascent method is guaranteed to converge to the optimal $\lambdav^\mathsf{opt}$ with an appropriate step size rule.

Repeating~\eqref{eq:lambda_update} until convergence yields $\lambdav^\mathsf{opt}$, the primal optimum is then recovered as $\pv^\mathsf{opt}=\pv^\mathsf{opt}(\lambdav^\mathsf{opt})$ and passed to the outer \ac{BCD} loop. Notably, the closed-form expression~\eqref{eq:pkopt} is fully separable across $k$, so all user powers can be evaluated in parallel during each dual iteration.

\subsection{Optimizing the MiLAC Precoding Matrix $\Fm$}\label{sec:OptF}
Finally, we optimize $\Fm$ given $\pv$ and $\{\omega_k,u_k\}$. Omitting all the terms independent of $\Fm$ in~\eqref{eq:WMMSE} yields
\begin{subequations}\label{eq:F_opt}
\begin{align}
	\min_{\Fm} \quad & \mathrm{Tr} \big(\Bm\Fm\mathrm{diag}(\pv)\Fm^\HH\big) - 2\mathrm{Re}\{\mathrm{Tr}(\Cm^\HH\Fm)\} \label{eq:F_obj}\\
	\mathrm{s.t.} \quad & \|\uv_n\odot\pv^{\frac{1}{2}}\|_2^2 \leq P_{n}^{\mathsf{ANT}}, \quad \forall n, \label{eq:F_ant}\\
	& \|\Fm\|_2 \leq {1}/{2}, \label{eq:F_snc}
\end{align}
\end{subequations}
where
\begin{align}
	\Bm &\triangleq \sum_{k=1}^K \omega_k |u_k|^2 \hv_k \hv_k^\HH, \\
	\Cm &\triangleq [\sqrt{p_1}\omega_1u_1\hv_1,\sqrt{p_2}\omega_2u_2\hv_2,\ldots,\sqrt{p_K}\omega_Ku_K\hv_K].
\end{align}
Since $\Bm \succeq \zerov$ and $\mathrm{diag}(\pv)\succeq \zerov$, the objective in~\eqref{eq:F_opt} is convex in $\Fm$, while the feasible set is also convex. Hence, \eqref{eq:F_opt} is a convex optimization problem and can also be solved by generic convex solvers such as CVXPY~\cite{Diamond2016CVXPY}. %

\subsection{Summary and Complexity Analysis} 
The overall algorithm for solving Problem~\eqref{eq:problem} is summarized in Algorithm~\ref{alg:fc_bcd}. Starting from a feasible initialization $(\Fm^{(0)},\pv^{(0)})$, the proposed method alternates among the closed-form auxiliary-variable update, the duality-based power update for $\pv$, and the convex $\Fm$-update. {Assuming that each block subproblem is solved exactly, every update preserves feasibility and does not decrease the \ac{WMMSE} objective in~\eqref{eq:WMMSE}. Since $R$ is bounded above under finite power budgets, $\|\Fm\|_2\leq 1/2$, and strictly positive noise powers, the \ac{WMMSE} objective is also bounded above. Its values therefore converge to a finite limit. %
This establishes convergence in objective value.}

\begin{algorithm}[t]
\caption{Proposed Iterative Algorithm for Problem~\eqref{eq:problem}}
\label{alg:fc_bcd}
\begin{algorithmic}[1]
\Statex \textbf{Input:} Known channel $\Hm=[\hv_1,\ldots,\hv_K]$, power budgets $\{P_k^{\mathsf{RFC}}\}_{k=1}^K$ and $\{P_n^{\mathsf{ANT}}\}_{n=1}^N$, noise powers $\{\sigma_k^2\}_{k=1}^K$, feasible initialization $(\Fm^{(0)},\pv^{(0)})$, tolerance $\varepsilon>0$
\State Outer iteration index $r\gets 0$
\Repeat
\State Update $\{u_k^{(r+1)}\!,\omega_k^{(r+1)}\}_{k=1}^K$ according to~\eqref{eq:uk}--\eqref{eq:ok}.
\State Update $\pv^{(r+1)}$ by iterating~\eqref{eq:pkopt} and~\eqref{eq:lambda_update} until the dual problem~\eqref{eq:pow_dual_problem} converges.
\State Update $\Fm^{(r+1)}$ by solving the convex subproblem~\eqref{eq:F_opt}.
\State $r\gets r+1$
\Until{the increase of the objective in~\eqref{eq:WMMSE} is below $\varepsilon$}
\State \Return $\Fm^{\mathsf{opt}}=\Fm^{(r)}$, $\pv^{\mathsf{opt}}=\pv^{(r)}$.
\end{algorithmic}
\end{algorithm}

Next, we characterize the computational complexity of Algorithm~\ref{alg:fc_bcd}. Let $I_{\mathsf{BCD}}$ denote the number of outer \ac{BCD} iterations, $I_{\lambda}$ the number of dual iterations for solving~\eqref{eq:pow_dual_problem}, and let $\mathcal{C}_{\Fm}(N,K)$ denote the complexity of solving the convex subproblem~\eqref{eq:F_opt} once by a generic solver. The auxiliary-variable update in~\eqref{eq:uk}--\eqref{eq:ok} requires $\mathcal{O}(NK^2)$ operations, since all effective channels $\{\hv_k^\HH\vv_i\}$ must be evaluated. In the power-allocation step, each dual iteration requires $\mathcal{O}(NK)$ operations to form $\theta_k(\lambdav)$ and the dual supergradient, so the overall complexity of the $\pv$-update is $\mathcal{O}(I_{\lambda}NK)$. The $\Fm$-update is dominated by solving~\eqref{eq:F_opt}, whose cost depends on the adopted generic solver and its internal conic reformulation; for example, in a CVXPY implementation with a first-order conic solver such as the splitting conic solver (SCS), this cost is captured by $\mathcal{C}_{\Fm}(N,K)$. Consequently, the overall complexity of Algorithm~\ref{alg:fc_bcd} is $\mathcal{O}\big(I_{\mathsf{BCD}}\big[NK^2+I_{\lambda}NK+\mathcal{C}_{\Fm}(N,K)\big]\big)$. Moreover, the updates of $\{u_k,\omega_k\}$ and the evaluation of $\pv^{\mathsf{opt}}(\lambdav)$ are separable across the users, which makes the proposed algorithm amenable to parallel implementation.

\section{An Iterative Algorithm For Solving~\eqref{eq:problem_part}}\label{sec:Sol12}
The same \ac{WMMSE} principle can be applied to Problem~\eqref{eq:problem_part}. The one-stream-per-subarray format yields a more decoupled structure, since each $\fv_k$ only affects the $k^\text{th}$ \ac{RFC} and its associated subarray. Using Lemma~\ref{lemma:WMMSE}, we substitute $a \leftarrow \sqrt{p_k}\hv_k^\HH[k]\fv_k$ and $b \leftarrow \sum_{i\neq k} p_i |\hv_k^\HH[i]\fv_i|^2 + \sigma_k^2$ for each user $k$, which yields the equivalent optimization problem
\begin{align}
	\max_{\pv,\{\fv_k,\omega_k,u_k\}} & \sum_{k=1}^K \ln\omega_k - \omega_k\Big(1 + |u_k|^2\Big(\sum_{i=1}^K p_i |\hv_k^\HH[i]\fv_i|^2 + \sigma_k^2\Big) \notag \\
	&\qquad\qquad\qquad - 2\mathrm{Re}\{\sqrt{p_k}u_k^*\hv_k^\HH[k]\fv_k\}\Big) \label{eq:WMMSE_part}
\end{align}
subject to the constraints in~\eqref{eq:problem_part}.
It can again be solved by a \ac{BCD} algorithm, where the variables $\{\omega_k,u_k\}$, $\pv$, and $\{\fv_k\}$ are updated in an alternating manner.

\subsection{Optimizing Auxiliary Variables $\{\omega_k,u_k\}$}
When $\{\fv_k\}$ and $\pv$ are fixed, the optimal auxiliary variables are obtained in closed form as
\begin{align}
	u_k^\mathsf{opt} &= \frac{\sqrt{p_k}\hv_k^\HH[k]\fv_k}{\sum_{i=1}^K p_i|\hv_k^\HH[i]\fv_i|^2 + \sigma_k^2}, \quad \forall k, \label{eq:uk_part}\\
	\omega_k^\mathsf{opt} &= \frac{1}{1-\sqrt{p_k}(u_k^\mathsf{opt})^*\hv_k^\HH[k]\fv_k}, \quad \forall k. \label{eq:ok_part}
\end{align}

\subsection{Optimizing the Power Allocation Vector $\pv$}
Given $\{\fv_k,\omega_k,u_k\}$, the power-allocation subproblem reads
\begin{subequations}\label{eq:pow_opt_part}
\begin{align}
		\min_{\pv} \quad & \sum_{k=1}^K d_k^\mathsf{p} p_k - c_k^\mathsf{p} \sqrt{p_k} \label{eq:pow_obj_part}\\
		\mathrm{s.t.} \quad & 0 \leq p_k \leq \bar P_k, \quad \forall k, \label{eq:pow_box_part}
\end{align}
\end{subequations}
where $c_k^\mathsf{p} \!\triangleq\! 2\omega_k\mathrm{Re}\{u_k^*\hv_k^\HH[k]\fv_k\}$,  $d_k^\mathsf{p} \!\triangleq\! \sum_{i=1}^K \omega_i|u_i|^2 |\hv_i^\HH[k]\fv_k|^2$, 
and $\bar P_k$ is the effective upper bound defined as 
\begin{equation}
	\bar P_k \triangleq \min\bigg\{P_k^{\mathsf{RFC}}, \frac{P_{(k-1)M+1}^{\mathsf{ANT}}}{|[\fv_k]_1|^2}, \ldots, \frac{P_{kM}^{\mathsf{ANT}}}{|[\fv_k]_M|^2}\bigg\}.
\end{equation}
Note that the one-stream-per-subarray architecture removes the coupling among different $p_k$ in the antenna constraints, so the problem is fully separable across the users.
Since the objective~\eqref{eq:pow_obj_part} is convex and the feasible set is a box, \eqref{eq:pow_opt_part} is a convex optimization problem. Moreover, with $d_k^\mathsf{p}\geq 0$, $\forall k$, the optimal power of each user is obtained in closed-form as
\begin{equation}\label{eq:pkopt_part}
	p_k^\mathsf{opt}=
	\begin{cases}
		0, & c_k^\mathsf{p} \leq 0,\\
		\min\left\{\bar P_k,\dfrac{(c_k^\mathsf{p})^2}{4(d_k^\mathsf{p})^2}\right\}, & c_k^\mathsf{p}>0,\ d_k^\mathsf{p}>0,\\
		\bar P_k, & c_k^\mathsf{p}>0,\ d_k^\mathsf{p}=0.
	\end{cases}
\end{equation}
Unlike the fully connected case, no dual iteration is needed for the power update under partial connectivity.

\subsection{Optimizing the MiLAC Precoding Vectors $\{\fv_k\}$}
Finally, we optimize $\{\fv_k\}$ for fixed $\pv$ and $\{\omega_k,u_k\}$. We note that the problem is separable across the users. Collecting the terms in~\eqref{eq:WMMSE_part} that depend on $\fv_k$ gives the following subproblem for each $k$:
\begin{subequations}\label{eq:fk_opt_part}
\begin{align}
		\min_{\fv_k} \quad & p_k\fv_k^\HH\mathbf{Q}_k\fv_k - 2\mathrm{Re}\{\mathbf{b}_k^\HH \fv_k\} \label{eq:fk_obj_part}\\
		\mathrm{s.t.} \quad & p_k|[\fv_k]_i|^2 \leq P_{(k-1)M+i}^{\mathsf{ANT}}, \quad \forall i=1,2,\ldots,M, \label{eq:fk_ant_part}\\
		& \|\fv_k\|_2 \leq \frac{1}{2}, \label{eq:fk_snc_part}
\end{align}
\end{subequations}
where 
\begin{align}
		\mathbf{Q}_k &\triangleq \sum_{i=1}^K \omega_i |u_i|^2 \hv_i[k]\hv_i^\HH[k], \\
		\mathbf{b}_k &\triangleq \sqrt{p_k}\omega_k u_k \hv_k[k].
\end{align}
Since $\mathbf{Q}_k \succeq \zerov$, the objective and feasible set in~\eqref{eq:fk_opt_part} are convex. Hence, each subproblem is a convex optimization problem and can be handled by generic convex solvers as described in Section~\ref{sec:OptF}. %

\subsection{Summary and Complexity Analysis}
The overall algorithm for solving Problem~\eqref{eq:problem_part} is summarized in Algorithm~\ref{alg:pc_bcd}. Starting from any feasible initialization $(\{\fv_k^{(0)}\},\pv^{(0)})$, the proposed method alternates among the closed-form auxiliary-variable update, the closed-form power update, and the convex $\{\fv_k\}$-update. {Assuming that each block subproblem is solved exactly, every update preserves feasibility and does not decrease the \ac{WMMSE} objective in~\eqref{eq:WMMSE_part}. As in the fully connected case, finite power budgets, $\|\fv_k\|_2\leq 1/2$, and strictly positive noise powers ensure that the sum-rate, and hence the \ac{WMMSE} objective, is bounded above. Therefore, the \ac{WMMSE} objective values converge to a finite limit. %
}

\begin{algorithm}[t]
\caption{Proposed Iterative Algorithm for Problem~\eqref{eq:problem_part}}
\label{alg:pc_bcd}
\begin{algorithmic}[1]
\Statex \textbf{Input:} Known channel $\Hm=[\hv_1,\ldots,\hv_K]$, power budgets $\{P_k^{\mathsf{RFC}}\}_{k=1}^K$ and $\{P_n^{\mathsf{ANT}}\}_{n=1}^N$, noise powers $\{\sigma_k^2\}_{k=1}^K$, feasible initialization $(\{\fv_k^{(0)}\!\},\pv^{(0)})$, tolerance $\varepsilon>0$
\State Partition each $\hv_k$ as $\hv_k=\big[\hv_k^\TT[1],\ldots,\hv_k^\TT[K]\big]^\TT$
\State Outer iteration index $r\gets 0$
\Repeat
\State Update $\{u_k^{(r+1)}\!,\omega_k^{(r+1)}\}_{k=1}^K$ according to~\eqref{eq:uk_part}--\eqref{eq:ok_part}.
\State Update $\pv^{(r+1)}$ according to~\eqref{eq:pkopt_part}.
\State Update $\{\fv_k^{(r+1)}\}_{k=1}^K$ by solving the convex subproblems in~\eqref{eq:fk_opt_part}.
\State $r\gets r+1$
\Until{the increase of the objective in~\eqref{eq:WMMSE_part} is below $\varepsilon$}
\State \Return $\Fm^{\mathsf{opt}}=\mathrm{blkdiag}\{\fv_1^{(r)},\fv_2^{(r)},\ldots,\fv_K^{(r)}\}$, $\pv^{\mathsf{opt}}=\pv^{(r)}$.
\end{algorithmic}
\end{algorithm}

Next, we characterize the computational complexity of Algorithm~\ref{alg:pc_bcd}. Let $I_{\mathsf{BCD}}^{\mathsf{p}}$ denote the number of outer \ac{BCD} iterations, and let $\mathcal{C}_{\fv}(M)$ denote the complexity of solving one convex subproblem in~\eqref{eq:fk_opt_part} by a generic solver. The auxiliary-variable update in~\eqref{eq:uk_part}--\eqref{eq:ok_part} requires $\mathcal{O}(K^2M)$ operations, since all effective channels $\hv_k^\HH[i]\fv_i$ must be evaluated. The power-update step requires $\mathcal{O}(K^2M)$ operations to form $\{c_k^\mathsf{p},d_k^\mathsf{p}\}$ and $\mathcal{O}(KM)$ operations to evaluate the effective bounds $\{\bar P_k\}$, after which~\eqref{eq:pkopt_part} is obtained in closed form. Hence, the total complexity of the power update is $\mathcal{O}(K^2M)$. The precoder update is dominated by solving the $K$ independent convex subproblems in~\eqref{eq:fk_opt_part}; for example, in a CVXPY implementation, this cost can be captured by $K\mathcal{C}_{\fv}(M)$, and the $K$ subproblems can also be solved in parallel. Consequently, the overall complexity of Algorithm~\ref{alg:pc_bcd} is $\mathcal{O}\big(I_{\mathsf{BCD}}^{\mathsf{p}}\big[K^2M + K\mathcal{C}_{\fv}(M)\big]\big)$. Moreover, the updates of $\{u_k,\omega_k\}$, $\{p_k\}$, and the $K$ convex $\fv_k$-subproblems are separable across the users, so the partially connected algorithm is also well suited for parallel implementation.

\section{Circuit-Level Realization and Mapping}\label{sec:Quant}
Sections~\ref{sec:Sol11} and~\ref{sec:Sol12} present algorithms for optimizing the \ac{MiLAC} precoding matrix \(\Fm\) without accounting for underlying circuit constraints. This does not fully address the practical design of the \ac{MiLAC} configuration, as the resulting \(\Fm\) is not always implementable using reconfigurable admittances $\{Y_{i,j}\}$, which are typically subject to limited tuning ranges. To bridge this gap, an additional mapping step is required to project the optimized \(\Fm\) onto the nearest realizable \ac{MiLAC} configuration. This section first analyzes and selects an appropriate circuit model for implementing these tunable admittances, and then discusses the mapping from \(\Fm\) to achievable $\{Y_{i,j}\}$, uncovering an ill-conditioning issue and proposing a mitigation method.

\subsection{Lumped Circuit Model for Reconfigurable Admittances}

\begin{figure}[t]
  \centering
  \includegraphics[width=0.9\linewidth]{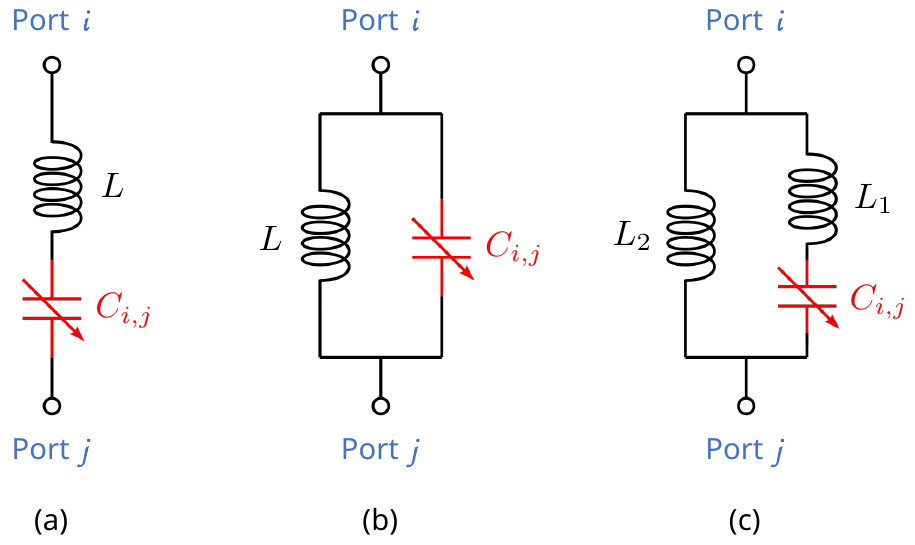}
  \caption{Three lumped-circuit topologies for implementing reconfigurable admittances. (a) Series LC branch. (b) Parallel LC branch. (c) Series LC branch with an additional shunt inductor. The capacitor is tunable, whereas all inductors are fixed.}
  \label{fig_circuit}
\end{figure}

Now, we consider the circuit model for each reconfigurable admittance $Y_{i,j}$ in the \ac{MiLAC} network shown in Fig.~\ref{fig_system}(a). Since the \ac{MiLAC} is assumed to be passive and lossless, each admittance is implemented by a simple lumped circuit consisting of inductors and capacitors. We assume that all inductors are fixed and only the capacitors are tunable. %
We present in Fig.~\ref{fig_circuit} three typical circuit topologies for reconfigurable admittances $Y_{i,j}$. Each design consists of one tunable capacitor $C_{i,j}$ and one or two fixed inductors denoted by $L$ or $\{L_1,L_2\}$. 

The tunable capacitance can be realized in various ways. For example, it can be implemented using a varactor, so $C_{i,j}$ is adjusted by tuning the bias voltage of the varactor, resulting in a quasi-continuous capacitance variation. Alternatively, it can be realized using a bank of fixed capacitors with digitally controlled switches, so $C_{i,j}$ is adjustable over a finite set of discrete values. In both cases, the achievable capacitance is constrained within a limited tuning range. For instance, a variable RF capacitor reported in~\cite{Sharaf2022Design} exhibits a tuning range from $\unit[0.091]{pF}$ to $\unit[6.04]{pF}$. 

For convenience, denote the effective susceptance by $B_{i,j}$, so that $Y_{i,j}=\mathsf{j}\,B_{i,j}$. Therefore, it is desirable to design a circuit realization for each admittance such that $B_{i,j}$ can cover a wide range (spanning across both positive and negative values) under the limited tuning range of $C_{i,j}$. A comparison of the three typical topologies is provided below.

\subsubsection{Series LC Branch} 
The first option is a series LC branch with one fixed inductor $L$ and one tunable capacitor $C_{i,j}$, as shown in Fig.~\ref{fig_circuit}(a). Its equivalent admittance is
\begin{equation}
	Y_{i,j}^{\mathsf{S}}
	=
	\frac{1}{\mathsf{j}\,\omega L + \frac{1}{\mathsf{j}\,\omega C_{i,j}}}
	=
	\mathsf{j}\,\frac{\omega C_{i,j}}{1-\omega^2LC_{i,j}},
\end{equation}
where $\omega=2\pi f$ is the angular frequency with $f$ being the signal frequency, and $B_{i,j} = \frac{\omega C_{i,j}}{1-\omega^2LC_{i,j}}$. This structure can generate both positive and negative susceptances, but it exhibits a pole at $C_{i,j}=1/(\omega^2L)$, leading to severe nonlinearity. If the operating capacitance range crosses or approaches this resonance point, the susceptance becomes extremely sensitive to capacitor perturbations and quantization errors. One can mitigate this issue by placing the resonance point outside the practical tuning interval, i.e., choosing a proper $L$ such that $1/(\omega^2L)$ lies outside the achievable range of $C_{i,j}$. However, this approach restricts the susceptance $B_{i,j}$ to only one side of the curve, i.e., either entirely positive or entirely negative, as demonstrated in Fig.~\ref{fig_BvsC}. 

\subsubsection{Parallel LC Branch}
The second option is a parallel LC branch, as shown in Fig.~\ref{fig_circuit}(b), whose equivalent admittance is
\begin{equation}
	Y_{i,j}^{\mathsf{P}}
	=
	\mathsf{j}\,\omega C_{i,j} + \frac{1}{\mathsf{j}\,\omega L}
	=
	\mathsf{j}\,\Big(\omega C_{i,j}-\frac{1}{\omega L}\Big).
\end{equation} 
This topology maintains perfect linearity as the susceptance depends linearly on $C_{i,j}$. Both positive and negative susceptances can be achieved by tuning $C_{i,j}$. However, its achievable range is limited by the available capacitance range, and the total tunable span grows only linearly with $C_{i,j}$. Consequently, this circuit design may be too restrictive when the target MiLAC susceptances need large positive or negative values.

\subsubsection{Series-Parallel LC Branch}\label{sec:SPLC}
The third option combines a series LC branch with an additional fixed shunt inductor, as shown in Fig.~\ref{fig_circuit}(c). Let $L_1$ denote the inductor in the series branch and $L_2$ denote the shunt inductor. The equivalent admittance is
\begin{equation}\label{eq:YSP}
	Y_{i,j}^{\mathsf{SP}}
	=
	\mathsf{j}\,\frac{\omega C_{i,j}}{1-\omega^2L_1C_{i,j}}
	+
	\frac{1}{\mathsf{j}\,\omega L_2}
	=
	\mathsf{j}\,\Big(
	\frac{\omega C_{i,j}}{1-\omega^2L_1C_{i,j}}
	-
	\frac{1}{\omega L_2}
	\Big).
\end{equation}
Compared with the pure series LC design, the extra shunt inductor provides an additional shift ${1}/{\omega L_2}$ to the susceptance curve, which controls its zero crossing. Therefore, by choosing $L_1$ properly we can place the resonance point outside the practical tuning interval, while by using the shunt inductor $L_2$ to center the operating region this design can simultaneously provide positive, negative, and near-zero susceptances.

\begin{figure}[t]
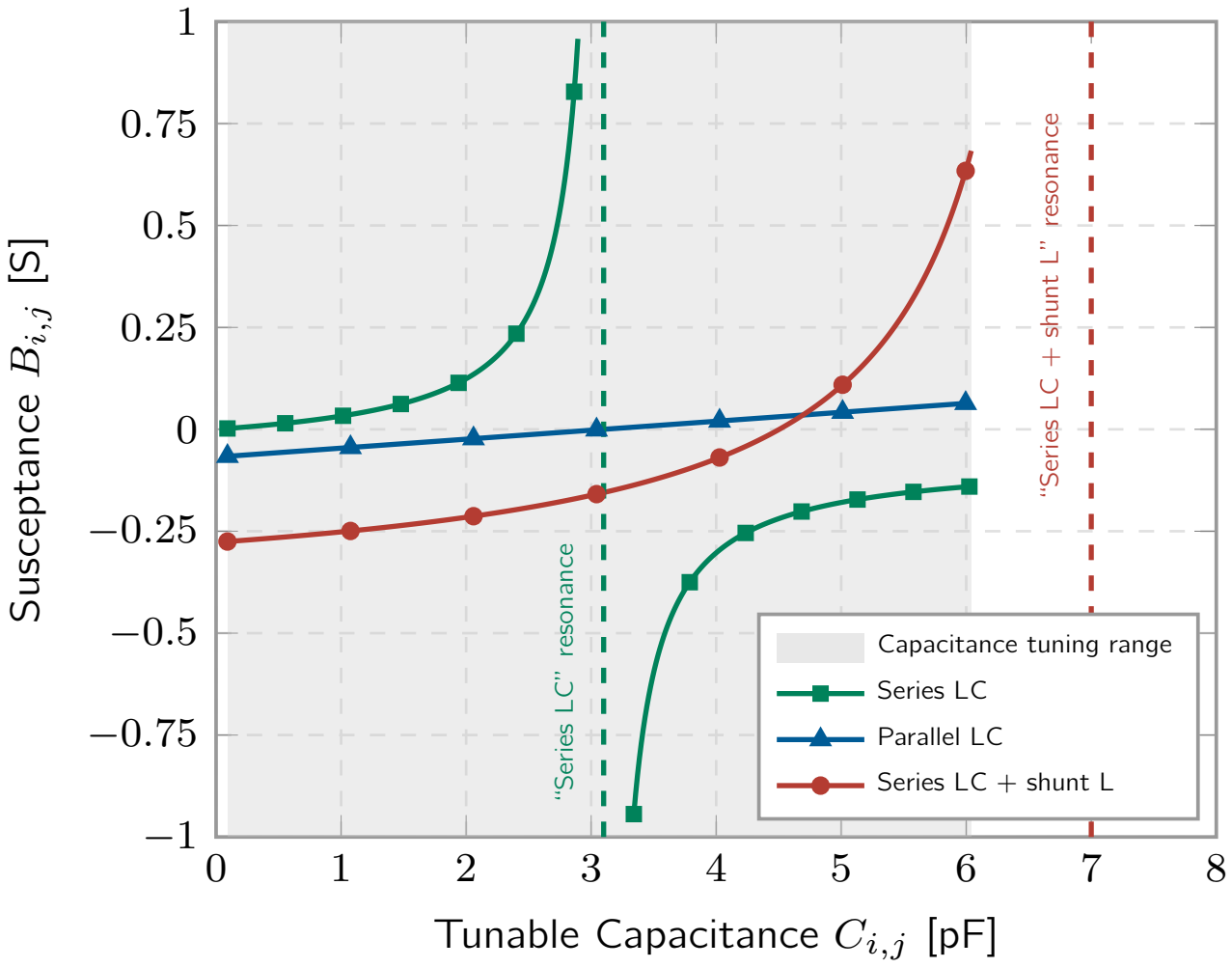

    \centering
    \include{fig_circuits.tex}
    \vspace{-2.5em}
    \caption{Equivalent susceptance $B_{i,j}$ as a function of tunable capacitance $C_{i,j}$ using the three circuit topologies. In this numerical example, $C_{i,j}\in[0.091,6.04]~\mathrm{pF}$ as in~\cite{Sharaf2022Design}, the series LC branch and parallel LC branch use $L=0.667~\mathrm{nH}$, and the series-parallel LC branch uses $L_1=0.295~\mathrm{nH}$ and $L_2=0.164~\mathrm{nH}$. The signal frequency is $f=\unit[3.5]{GHz}$.}
    \label{fig_BvsC}
\end{figure}

Figure~\ref{fig_BvsC} shows that the series LC branch exhibits a pole inside the tuning interval and hence suffers from excessive sensitivity near resonance, while the parallel LC branch varies smoothly with $C_{i,j}$ but provides a relatively narrow susceptance range. In contrast, the series-parallel LC structure preserves a much wider achievable susceptance range while keeping the resonance point outside the practical capacitance interval. Therefore, we adopt the third topology as the default lumped-circuit model for reconfigurable MiLAC admittances in the following. This circuit model has also been adopted in related works in the literature such as~\cite{Li2025Beyond}.

\subsection{Mapping Precoders to Achievable Admittances}\label{sec:mapping}
We now consider mapping a designed MiLAC precoding matrix ${\Fm}\in\mathbb{C}^{N\times K}$ to achievable admittances $\{{Y}_{i,j}\}$ (i.e., capacitances $\{C_{i,j}\}$) based on the series-parallel LC circuit described in Section~\ref{sec:SPLC}. The following analysis will focus on the fully connected architecture. The mapping for the partially connected case can be obtained by applying the same procedure to each sub-\ac{MiLAC} individually.

The first step is to construct a symmetric unitary scattering matrix ${\Sm}\in\mathbb{C}^{(K+N)\times(K+N)}$ that satisfies $[{\Sm}]_{K+1:K+N,1:K}=2\Fm$. Let
$2{\Fm} = \mathbf{U}_\mathsf{F} \mathbf{\Sigma}_\mathsf{F} \mathbf{V}_\mathsf{F}^\HH$ 
be the singular value decomposition of $2{\Fm}$, and $\sigma_1,\ldots,\sigma_R$ are the nonzero singular values where $R=\operatorname{rank}({\Fm})$. Then according to Proposition~1 in~\cite{Wu2026Microwave}, a feasible symmetric unitary scattering matrix is given by
\begin{equation}\label{eq:SasF}
{\Sm} = \begin{bmatrix}
\Sm_{11} & \big(2{\Fm}\big)^\TT \\
2{\Fm} & \Sm_{22}
\end{bmatrix},
\end{equation}
where 
\begin{align}
\Sm_{11} &= -\mathbf{V}_\mathsf{F}^*
{\footnotesize \begin{bmatrix}
\mathrm{diag}\Big(\sqrt{1-\sigma_1^2},\ldots,\sqrt{1-\sigma_R^2}\Big) & \mathbf{0} \\
\mathbf{0} & \Id_{K-R}
\end{bmatrix}}
\mathbf{V}_\mathsf{F}^\HH, \label{eq:S11}\\
\Sm_{22} &= \mathbf{U}_\mathsf{F}
{\footnotesize \begin{bmatrix}
\mathrm{diag}\Big(\sqrt{1-\sigma_1^2},\ldots,\sqrt{1-\sigma_R^2}\Big) & \mathbf{0} \\
\mathbf{0} & \Id_{N-R}
\end{bmatrix}}
\mathbf{U}_\mathsf{F}^\TT. \label{eq:S22}
\end{align}

According to Remark~\ref{rmk1}, the corresponding network admittance matrix is then calculated as
\begin{equation}
	{\Ym} = \frac{1}{Z_0}\left(\Id-{\Sm}\right)\left(\Id+{\Sm}\right)^{-1}.
\end{equation}
Finally, the value of each reconfigurable admittance component is determined by~\cite{Nerini2025Analog}
\begin{equation}\label{eq:YijasY}
		{Y}_{i,j} = \begin{cases}
			-[{\Ym}]_{i,j}, & i\neq j \\
			\sum_{p=1}^{K+N} [{\Ym}]_{p,j}, & i=j
		\end{cases},
\end{equation}
and $B_{i,j} = \mathrm{Im}(Y_{i,j})$. Further, each $C_{i,j}$ has a bijective mapping to $Y_{i,j}$ within the operation range, according to~\eqref{eq:YSP}.

\begin{remark}
	The mapping between $\Fm$ and $\{Y_{i,j}\}$ is not guaranteed to be bijective. In particular, the same $\Fm$ can be realized by multiple sets of admittances $\{Y_{i,j}\}$. The procedure presented above provides one such solution for a given $\Fm$, but it is not necessarily unique.
\end{remark}

\begin{remark}
	There is no guarantee that the obtained admittances $\{Y_{i,j}\}$ are realizable under the adopted circuit model. For example, the required susceptance $B_{i,j}$ may correspond to a capacitance $C_{i,j}$ that exceeds its achievable range. This issue will be further discussed in the following subsections.
\end{remark}

\subsection{Ill-Conditioning of the Precoder-Admittance Mapping}
We here note that the above mapping can be highly ill-conditioned. Since ${\Sm}$ is unitary, it admits the eigenvalue decomposition
\begin{equation}
	{\Sm}=\mathbf{U}_{\mathsf{S}} \operatorname{diag}(\lambda_1,\ldots,\lambda_{K+N})\mathbf{U}_{\mathsf{S}}^\HH,
\end{equation}
where $|\lambda_i|=1$ and hence $\lambda_i=e^{\mathsf{j}\,\theta_i}$ for a $\theta_i\in(-\pi,\pi]$, $i=1,\ldots,K+N$. Therefore,
\begin{equation}
	{\Ym}=\frac{1}{Z_0}\mathbf{U}_{\mathsf{S}}\operatorname{diag}\!\left(\frac{1-\lambda_1}{1+\lambda_1},\ldots,\frac{1-\lambda_{K+N}}{1+\lambda_{K+N}}\right)\mathbf{U}_{\mathsf{S}}^\HH.
\end{equation}
Using $\lambda_i=e^{\mathsf{j}\,\theta_i}$, we have
\begin{equation}
	\frac{1-\lambda_i}{1+\lambda_i}=-\mathsf{j}\,\tan\!\left(\frac{\theta_i}{2}\right),\quad i=1,2,\ldots,K+N.
\end{equation}
This actually implies that (i) the entries of ${\Ym}$ are purely imaginary and (ii) these entries may become arbitrarily large when some eigenvalue of ${\Sm}$ approaches $-1$, i.e., when $\theta_i\rightarrow \pi$. This indicates that even a bounded precoding matrix ${\Fm}$ may induce extremely large susceptances. We now present two numerical examples to illustrate this effect intuitively, where we set $K=2$ and $N=3$.

\subsubsection{A Well-Conditioned Precoder $\Fm_\mathsf{w}$}
\begin{equation}
{\Fm}_{\mathsf{w}}=
\begin{bmatrix}
0.30+0.10\,\mathsf{j} & 0 \\
0 & 0.20-0.15\,\mathsf{j} \\
0 & 0
\end{bmatrix},
\end{equation}
for which $\|{\Fm}_{\mathsf{w}}\|_2=0.316$. The corresponding scattering matrix $\Sm_\mathsf{w}$ and admittance matrix $\Ym_\mathsf{w}$ are given in~\eqref{eq:wellC} at the top of the next page. In this example, all susceptances $\{B_{i,j}\}$ lie approximately in $\unit[{[-0.247,\,0.295]}]{S}$, which is realizable using the series-parallel LC circuit based on Fig.~\ref{fig_BvsC}.

\subsubsection{An Ill-Conditioned Precoder $\Fm_\mathsf{e}$}
\begin{equation}
{\Fm}_{\mathsf{e}}=
\begin{bmatrix}
0.4999+10^{-6}\,\mathsf{j} & 0 \\
0 & 0.4999-10^{-6}\,\mathsf{j} \\
0 & 0
\end{bmatrix},
\end{equation}
for which $\|{\Fm}_{\mathsf{e}}\|_2=0.499999$. The corresponding scattering matrix $\Sm_\mathsf{e}$ and admittance matrix $\Ym_\mathsf{e}$ are given in~\eqref{eq:illC} at the top of the next page. In this example, all susceptances $\{B_{i,j}\}$ lie approximately in $\unit[{[-1.02\times 10^{4},\,1.00\times 10^{4}]}]{S}$, which is significantly beyond the realizable range in Fig.~\ref{fig_BvsC}.

While both $\Fm_\mathsf{w}$ and $\Fm_\mathsf{e}$ satisfy the constraint $\|{\Fm}\|_2 \leq 1/2$, the latter results in an ill-conditioned mapping corresponding to unrealizable admittances. %

\begin{figure*}[!t]
\begingroup
\footnotesize
\setlength{\arraycolsep}{3pt}
\begin{equation}\label{eq:wellC}
	\begin{aligned}
{\Sm}_{\mathsf{w}} &\approx
\begin{bmatrix}
-0.775 & 0 & 0.600+0.200\,\mathsf{j} & 0 & 0 \\
0 & -0.866 & 0 & 0.400-0.300\,\mathsf{j} & 0 \\
0.600+0.200\,\mathsf{j} & 0 & 0.620+0.465\,\mathsf{j} & 0 & 0 \\
0 & 0.400-0.300\,\mathsf{j} & 0 & 0.243-0.831\,\mathsf{j} & 0 \\
0 & 0 & 0 & 0 & 1
\end{bmatrix},\quad
{\Ym}_{\mathsf{w}} \approx
\begin{bmatrix}
0.472\,\mathsf{j} & 0 & -0.178\,\mathsf{j} & 0 & 0 \\
0 & -0.371\,\mathsf{j} & 0 & 0.124\,\mathsf{j} & 0 \\
-0.178\,\mathsf{j} & 0 & 0.060\,\mathsf{j} & 0 & 0 \\
0 & 0.124\,\mathsf{j} & 0 & -0.027\,\mathsf{j} & 0 \\
0 & 0 & 0 & 0 & 0
\end{bmatrix}.
\end{aligned}
\end{equation}
\endgroup
\vspace{-1.5em}
\end{figure*}

\begin{figure*}[!t]
\begingroup
\footnotesize
\setlength{\arraycolsep}{3pt}
\begin{equation}\label{eq:illC}
	\begin{aligned}
&{\Sm}_{\mathsf{e}} \!\approx\!
\begin{bmatrix}
-0.002 & 0 & 1+2\!\times\! 10^{-6}\,\mathsf{j} & 0 & 0 \\
0 & -0.020 & 0 & 1-2\!\times\! 10^{-6}\,\mathsf{j} & 0 \\
1+2\!\times\! 10^{-6}\,\mathsf{j} & 0 & 0.002 & 0 & 0 \\
0 & 1-2\!\times\! 10^{-6}\,\mathsf{j} & 0 & 0.020 & 0 \\
0 & 0 & 0 & 0 & 1
\end{bmatrix},\ 
{\Ym}_{\mathsf{e}} \!\approx\!
\begin{bmatrix}
1\!\times\! 10^{4}\,\mathsf{j} & 0 & -1\!\times\! 10^{4}\,\mathsf{j} & 0 & 0 \\
0 & -1.04\!\times\! 10^{4}\,\mathsf{j} & 0 & 1.02\!\times\! 10^{4}\,\mathsf{j} & 0 \\
-1\!\times\! 10^{4}\,\mathsf{j} & 0 & 1\!\times\! 10^{4}\,\mathsf{j} & 0 & 0 \\

0 & 1.02\!\times\! 10^{4}\,\mathsf{j} & 0 & -1\!\times\! 10^{4}\,\mathsf{j} & 0 \\
0 & 0 & 0 & 0 & 0
\end{bmatrix}.
\end{aligned}
\end{equation}
\endgroup
\vspace{-1.5em}
\end{figure*}

\subsection{A Mitigation Method via Column-Phase Refinement}
In this subsection, we propose a simple yet effective method to alleviate the ill-conditioning issue revealed above. We first note a key observation outlined in the following proposition.
\begin{proposition}
	For any diagonal phase matrix
\begin{equation}\label{eq:Psi}
	\Psim=\operatorname{diag}\!\left(e^{\mathsf{j}\,\psi_1},\ldots,e^{\mathsf{j}\,\psi_K}\right),
\end{equation}
replacing $\Fm$ with $\tilde{\Fm} \triangleq {\Fm}\Psim$ does not change the sum-rate objective or the related constraints in~\eqref{eq:problem}. 
\end{proposition}

\begin{proof}
	It is straightforward to verify that for every user pair $(k,i)$, $|\hv_k^\HH\vv_ie^{\mathsf{j}\,\psi_i}|^2 = |\hv_k^\HH\vv_i|^2$. For every antenna $n$, $\sum_{i=1}^K p_i |[\tilde{\Fm}]_{n,i}|^2 = \sum_{i=1}^K p_i |[\Fm]_{n,i}|^2$. Moreover, $\|\tilde{\Fm}\|_2=\|{\Fm}\Psim\|_2=\|{\Fm}\|_2$ because $\Psim$ is unitary. Hence, the communication objective and constraints are invariant to column-phase rotations of $\Fm$.
\end{proof}

While the column-phase rotation does not change the communication performance, it generally changes the associated completion ${\Sm}(\tilde{\Fm})$, the admittance matrix ${\Ym}(\tilde{\Fm})$, and hence the component susceptances $\{B_{i,j}\}$. Therefore, one can optimize the phase matrix $\Psim$ to reduce the mismatch between the mapped susceptances and the achievable interval of the adopted series-parallel circuit model.

\subsubsection{Column-Phase Refinement Problem Formulation}
Denote by $\mathcal{B}_{\mathsf{SP}}\triangleq [B_{\mathsf{min}},B_{\mathsf{max}}]$ the achievable susceptance interval induced by~\eqref{eq:YSP} over the practical tuning range of $C_{i,j}$. For a given $\Fm$, let $B_{i,j}(\Psim)$ denote the susceptance obtained after applying the phase rotation $\tilde{\Fm}=\Fm\Psim$ and then executing the mapping in Section~\ref{sec:mapping}. We then solve
\begin{equation}\label{eq:objPsi}
\min_{\Psim}
\sum_{1\le i\le j\le K+N}
\Big(B_{i,j}(\Psim)-\Pi_{\mathcal{B}_{\mathsf{SP}}}\big(B_{i,j}(\Psim)\big)\Big)^2,
\end{equation}
subject to~\eqref{eq:Psi}. Here, $\Pi_{\mathcal{B}_{\mathsf{SP}}}(x)\!=\min\big\{B_{\mathsf{max}},\max\{B_{\mathsf{min}},x\}\big\}$. This objective directly measures the total realizability violation of the mapped susceptances. This problem can be solved using first-order methods such as gradient descent, as detailed below. 

\subsubsection{A Gradient-Based Solution to~\eqref{eq:objPsi}}
To compute the gradient, we first note the following proposition.
\begin{proposition}\label{prop:II}
	Let ${\Sm}(\Fm)$ denote the matrix function of the scattering matrix completion from $\Fm$ according to~\eqref{eq:SasF}--\eqref{eq:S22}. For any diagonal phase matrix $\Psim$ satisfying~\eqref{eq:Psi}, we have
	\begin{equation}
	{\Sm}(\Fm\Psim)=\mathbf{P}(\Psim)\,{\Sm}(\Fm)\,\mathbf{P}(\Psim),
	\end{equation}
	where $\mathbf{P}(\Psim)$ is defined as
	\begin{equation}
\mathbf{P}(\Psim)\triangleq
\begin{bmatrix}
\Psim & \mathbf{0}\\
\mathbf{0} & \Id_N
\end{bmatrix}.
\end{equation}
\end{proposition}
\begin{proof}
	Again, let $2\Fm=\mathbf{U}_{\mathsf{F}}\mathbf{\Sigma}_{\mathsf{F}}\mathbf{V}_{\mathsf{F}}^\HH$ be the singular value decomposition used in~\eqref{eq:SasF}. We have
	\begin{equation}\label{eq:2FPsi}
	2\Fm\Psim
	=
	\mathbf{U}_{\mathsf{F}}\mathbf{\Sigma}_{\mathsf{F}}\mathbf{V}_{\mathsf{F}}^\HH\Psim
	=
	\mathbf{U}_{\mathsf{F}}\mathbf{\Sigma}_{\mathsf{F}}\widetilde{\mathbf{V}}_{\mathsf{F}}^\HH,
	\end{equation}
	where $\widetilde{\mathbf{V}}_{\mathsf{F}}\triangleq \Psim^\HH\mathbf{V}_{\mathsf{F}}$ is also unitary. Therefore, the singular values and the left singular vectors remain unchanged, while the right singular vectors are rotated by $\Psim^\HH$. Substituting~\eqref{eq:2FPsi} into~\eqref{eq:S11} yields
	\begin{equation}\notag
	\Sm_{11}(\Fm\Psim)
	=
	-\widetilde{\mathbf{V}}_{\mathsf{F}}^* \mathbf{D}\,\widetilde{\mathbf{V}}_{\mathsf{F}}^\HH
	=
	-\Psim\mathbf{V}_{\mathsf{F}}^* \mathbf{D}\,\mathbf{V}_{\mathsf{F}}^\HH\Psim
	=
	\Psim\Sm_{11}(\Fm)\Psim,
	\end{equation}
	where $\mathbf{D}$ denotes the block-diagonal matrix on the right-hand side of~\eqref{eq:S11}. The lower-right block in~\eqref{eq:SasF} is unchanged, i.e., $\Sm_{22}(\Fm\Psim)=\Sm_{22}(\Fm)$, because it only depends on $\mathbf{U}_{\mathsf{F}}$ and the singular values. Moreover, the off-diagonal blocks satisfy
	\begin{equation}
	(2\Fm\Psim)^\TT=\Psim(2\Fm)^\TT,\qquad
	2\Fm\Psim=(2\Fm)\Psim.
	\end{equation}
	Collecting the four blocks yields
	\begin{equation}\notag
	{\Sm}(\Fm\Psim)
	=
	\begin{bmatrix}
	\Psim\Sm_{11}(\Fm)\Psim & \Psim(2\Fm)^\TT\\
	2\Fm\Psim & \Sm_{22}(\Fm)
	\end{bmatrix}
	=
	\mathbf{P}(\Psim)\,{\Sm}(\Fm)\,\mathbf{P}(\Psim),
	\end{equation}
	which completes the proof.
\end{proof}

This proposition enables an explicit derivative formula with respect to each phase variable. For the $k^\text{th}$ phase, let $\mathbf{E}_k\triangleq\mathrm{blkdiag}(\mathbf{e}_k\mathbf{e}_k^\TT,\mathbf{0}_{N\times N})$, where $\mathbf{e}_k$ is the $k^\text{th}$ column of the $K$-dimensional identity matrix. Since $\mathbf{P}(\Psim)$ is diagonal, we have
\begin{equation}
\frac{\partial \mathbf{P}(\Psim)}{\partial \psi_k}
=
\mathsf{j}\,\mathbf{E}_k\mathbf{P}(\Psim)
=
\mathsf{j}\,\mathbf{P}(\Psim)\mathbf{E}_k.
\end{equation}
Applying the product rule to the identity
${\Sm}(\Fm\Psim)=\mathbf{P}(\Psim)\,{\Sm}(\Fm)\,\mathbf{P}(\Psim)$
established in Proposition~\ref{prop:II} yields
\begin{align}
\frac{\partial {\Sm}(\Fm\Psim)}{\partial \psi_k} &= \mathsf{j}\,\mathbf{E}_k \mathbf{P}(\Psim) {\Sm}(\Fm)\mathbf{P}(\Psim) + \mathsf{j}\,\mathbf{P}(\Psim){\Sm}(\Fm)\mathbf{P}(\Psim)\mathbf{E}_k \notag\\
&= \mathsf{j}\big(\mathbf{E}_k{\Sm}(\Fm\Psim)+{\Sm}(\Fm\Psim)\mathbf{E}_k\big).\label{eq:pSppsi}
\end{align}

In the following, we denote ${\Sm}(\Fm\Psim)$ as ${\Sm}$ for brevity. 
It is trivial that ${\Ym} = \frac{1}{Z_0}\left(\Id-{\Sm}\right)\left(\Id+{\Sm}\right)^{-1}=\frac{1}{Z_0}\big(2(\Id+{\Sm})^{-1}-\Id\big)$. Using basic identity $\frac{\partial \Am^{-1}}{\partial x} = -\Am^{-1}\frac{\partial \Am}{\partial x}\Am^{-1}$, we have
\begin{equation}
\frac{\partial {\Ym}}{\partial \psi_k}
=
-\frac{2}{Z_0}(\Id+{\Sm})^{-1}
\frac{\partial {\Sm}}{\partial \psi_k}
(\Id+{\Sm})^{-1},
\end{equation}
where ${\partial {\Sm}}/{\partial \psi_k}$ is derived in~\eqref{eq:pSppsi}.
Since the mapping from ${\Ym}$ to the component admittances $\{Y_{i,j}\}$ is linear as described in~\eqref{eq:YijasY}, $\partial B_{i,j}/\partial \psi_k$ follows directly from the above expressions. Let $\mathscr{F}$ denote the objective function in~\eqref{eq:objPsi}. At all differentiable points, one can readily verify that
\begin{equation}
\frac{\partial \mathscr{F}}{\partial \psi_k}
=
\sum_{1\le i\le j\le K+N}
2\,\big(B_{i,j}-\Pi_{\mathcal{B}_{\mathsf{SP}}}(B_{i,j})\big)
\frac{\partial B_{i,j}}{\partial \psi_k}.
\end{equation}
This allows us to update the phase variables by a projected first-order step as
\begin{equation}\label{eq:gradPsi}
\psi_k^{(t+1)}
=
\Big[\psi_k^{(t)}-\mu_t\frac{\partial \mathscr{F}}{\partial \psi_k}\Big]_{2\pi},
\quad k=1,2,\ldots,K,
\end{equation}
where $t$ denotes the iteration index, $[\cdot]_{2\pi}$ denotes modulo-$2\pi$ projection, and $\mu_t>0$ is a stepsize. 

\begin{algorithm}[t]
\caption{Refinement Phase Matrix Optimization}
\label{alg:phase_refine}
\algtext*{EndIf}
\algtext*{EndFor}
\begin{algorithmic}[1]
\Statex \textbf{Input:} Precoder $\Fm$, achievable susceptance interval $\mathcal{B}_{\mathsf{SP}}$, maximum number of trials $T$
\State Initialize $\Psim^{\mathsf{opt}}=\mathbf{I}_K$ and $f^{\mathsf{opt}}=\mathscr{F}(\Fm,\mathbf{I}_K)$.
\If{$f^{\mathsf{opt}}=0$}
\State \Return $\Psim^{\mathsf{opt}}$
\EndIf
\For{$m=1,2,\ldots,T$}
\State Draw a random diagonal phase matrix $\Psim^{(m)}$.
\If{$\mathscr{F}(\Fm,\Psim^{(m)})=0$}
\State \Return $\Psim^{(m)}$
\EndIf
\State Apply~\eqref{eq:gradPsi} to $\Psim^{(m)}$ and obtain an optimized $\tilde{\Psim}^{(m)}$.
\State Compute $f^{(m)}=\mathscr{F}(\Fm,\tilde{\Psim}^{(m)})$.
\If{$f^{(m)}=0$}
\State \Return $\tilde{\Psim}^{(m)}$
\ElsIf{$f^{(m)}<f^{\mathsf{opt}}$}
\State Update $\Psim^{\mathsf{opt}}=\tilde{\Psim}^{(m)}$ and $f^{\mathsf{opt}}=f^{(m)}$.
\EndIf
\EndFor
\State \Return $\Psim^{\mathsf{opt}}$
\end{algorithmic}
\end{algorithm}

Note that $\mathscr{F}$ depends on both $\Fm$ and $\Psim$, and can therefore be written as $\mathscr{F}(\Fm,\Psim)$ to characterize the circuit realizability of a \ac{MiLAC} precoder $\Fm$ under the refinement phase matrix $\Psim$. Based on this, we design a procedure for optimizing the refinement phase matrix~$\Psim$, as summarized in Algorithm~\ref{alg:phase_refine}.

\section{Simulation Results}\label{sec:sims}

\subsection{Simulation Configuration}

\subsubsection{System Setup}
We consider a \ac{BS} with $N=60$ transmit antennas serving $K=3$ users. For the partially connected architecture, each \ac{RFC} drives $M=N/K=20$ antennas. The channels are generated using the DeepMIMO dataset under the ``asu\_campus\_3p5'' scenario~\cite{Alkhateeb2019}. {In the channel generation, the BS and user antenna shapes are set to $[60,1]$ and $[1,1]$, respectively.} {Unless otherwise stated, each curve shown in this section is averaged over 100 channel realizations.} {Each channel realization is formed by randomly selecting $K=3$ valid users without replacement. The reported narrowband channel is obtained from a single selected subcarrier, namely subcarrier index 256 out of 512 OFDM subcarriers over a total bandwidth of $\unit[10]{MHz}$ at a carrier frequency of $\unit[3.5]{GHz}$. Therefore, the effective bandwidth is approximately $\unit[19.53]{kHz}$, and using a thermal-noise density of $-174~\mathrm{dBm/Hz}$ together with a receiver noise figure of $7~\mathrm{dB}$, the corresponding noise power is approximately $\unit[-124.1]{dBm}$.} We set $P_k^{\mathsf{RFC}}=P_{\mathsf{RFC}}$ for all $k$ and $P_n^{\mathsf{ANT}}=P_{\mathsf{ANT}}$ for all $n$, with a proportional relation $NP_{\mathsf{ANT}}=\frac{K}{4} P_{\mathsf{RFC}}$; this choice is consistent with the passivity constraint $\|\Fm\|_2\le 1/2$, under which the total antenna-side transmit power is upper-bounded by one quarter of the total \ac{RFC}-side power.

\subsubsection{Circuit Setup}
{For the circuit-aware studies, the reconfigurable admittances adopt the series-parallel LC circuit model in Section~\ref{sec:SPLC}. We set each $C_{i,j}\in[0.091,6.04]~\mathrm{pF}$, the series inductor $L_1=\unit[0.295]{nH}$, the shunt inductor $L_2=\unit[0.164]{nH}$, and $Z_0=50~\Omega$, consistent with Fig.~\ref{fig_BvsC} and~\eqref{eq:YSP}. Substituting the stated parameter values into~\eqref{eq:YSP} gives an achievable susceptance range of $\mathcal{B}_{\mathsf{SP}}\approx\unit[{[-0.275,0.683]}]{S}$.}

\subsubsection{Benchmark Setup}
For the optimization algorithms, since this is the first work studying \ac{MiLAC} precoding under per-\ac{RFC} and per-antenna power constraints, we compare the proposed methods with existing algorithms developed under the sum-power constraint, such as Algorithm~2 in~\cite{Wu2026Microwave}. This benchmark algorithm essentially optimizes the same sum-rate objective with the same spectral-norm constraint on the \ac{MiLAC} precoder, but adopts only a simplified sum-power constraint, $\mathbf{1}^\TT\pv \leq \sum_{k=1}^K P_k^{\mathsf{RFC}}$, to limit the total transmit power across the $K$ \acp{RFC}. {Whenever a precoding design violates the individual power limits of the \acp{RFC} or antennas, the designed $(\Fm,\pv)$ cannot be produced exactly by the practical hardware. In that case, what matters is the effective precoders after the excessive \ac{RFC} powers and antenna outputs are saturated by the physical limits. To capture this practically achievable effect, we use the following saturation model: we first clip each \ac{RFC} power to its maximum value, and then, for each antenna, scale the corresponding row of $\Fm$ when its output power exceeds the antenna limit. Let $(\Fm^{\mathsf{sat}},\pv^{\mathsf{sat}})$ denote the effective precoding solution after this hardware-limited saturation.} They can be computed as
\begin{equation}\label{eq:HS}
	p_k^{\mathsf{sat}}\!=\min\!\big\{\!\max\{p_k,0\},P_k^{\mathsf{RFC}}\big\},\quad 
	[\Fm^{\mathsf{sat}}]_{n,:}\!=\alpha_n[\Fm]_{n,:}, 
\end{equation} 
where $\alpha_n=\min\Big\{1,\sqrt{{P_n^{\mathsf{ANT}}}/{\big(\sum_{k=1}^K |[\Fm]_{n,k}|^2 p_k^{\mathsf{sat}}\big)}}\Big\},\ \forall n$. {This operation can be applied to any candidate precoding design to reflect the actual performance that would be observed after deployment on hardware with per-\ac{RFC} and per-antenna limits. For the proposed method, the saturation is inactive because it inherently satisfies these constraints.}

For the architectures, we compare \ac{MiLAC} with fully digital and hybrid digital-analog architectures, as detailed below. 
\begin{itemize}
		\item For the fully digital benchmark, the precoder is implemented in the digital domain by a matrix $\Vm\in\mathbb{C}^{N\times K}$. It is optimized for the same sum-rate objective subject to the per-antenna power constraints $\sum_{k=1}^K |[\Vm]_{n,k}|^2 \leq P_n^{\mathsf{ANT}}, \ \forall n$. Since each antenna is driven by its own \ac{RFC} in this architecture, the per-\ac{RFC} constraint is equivalent to the per-antenna constraint and is therefore omitted. This benchmark is optimized using Algorithm~3 in~\cite{Zhao2023Rethinking}.
	\item For the hybrid digital-analog benchmark, the precoder is represented as the product of an analog precoder $\Fm_\mathsf{RF}\in\mathbb{C}^{N\times K}$ and a digital precoder $\Fm_\mathsf{BB}\in\mathbb{C}^{K\times K}$, i.e., $\Vm=\Fm_\mathsf{RF}\Fm_\mathsf{BB}$. We assume $K$ \acp{RFC} to maintain consistency with the MiLAC system. The analog precoder is implemented using phase shifters and satisfies the constant-modulus constraint $|[\Fm_\mathsf{RF}]_{n,k}|={1}/{\sqrt{N}}$, while the digital baseband precoder $\Fm_\mathsf{BB}$ is designed under per-\ac{RFC} and per-antenna power constraints~\cite{Lopez2022Hybrid}, given by
\begin{align}
	\|[\Fm_\mathsf{BB}]_{k,:}\|_2^2 &\leq P_k^\mathsf{RFC},\quad \forall k, \\
	\|[\Fm_\mathsf{RF}\Fm_\mathsf{BB}]_{n,:}\|_2^2 &\leq P_n^\mathsf{ANT},\quad \forall n.
\end{align}
This benchmark is optimized using the MO-AltMin Algorithm in~\cite{Yu2016Alternating}.
\end{itemize}  

\subsection{Performance Evaluation}

\begin{figure}[t]
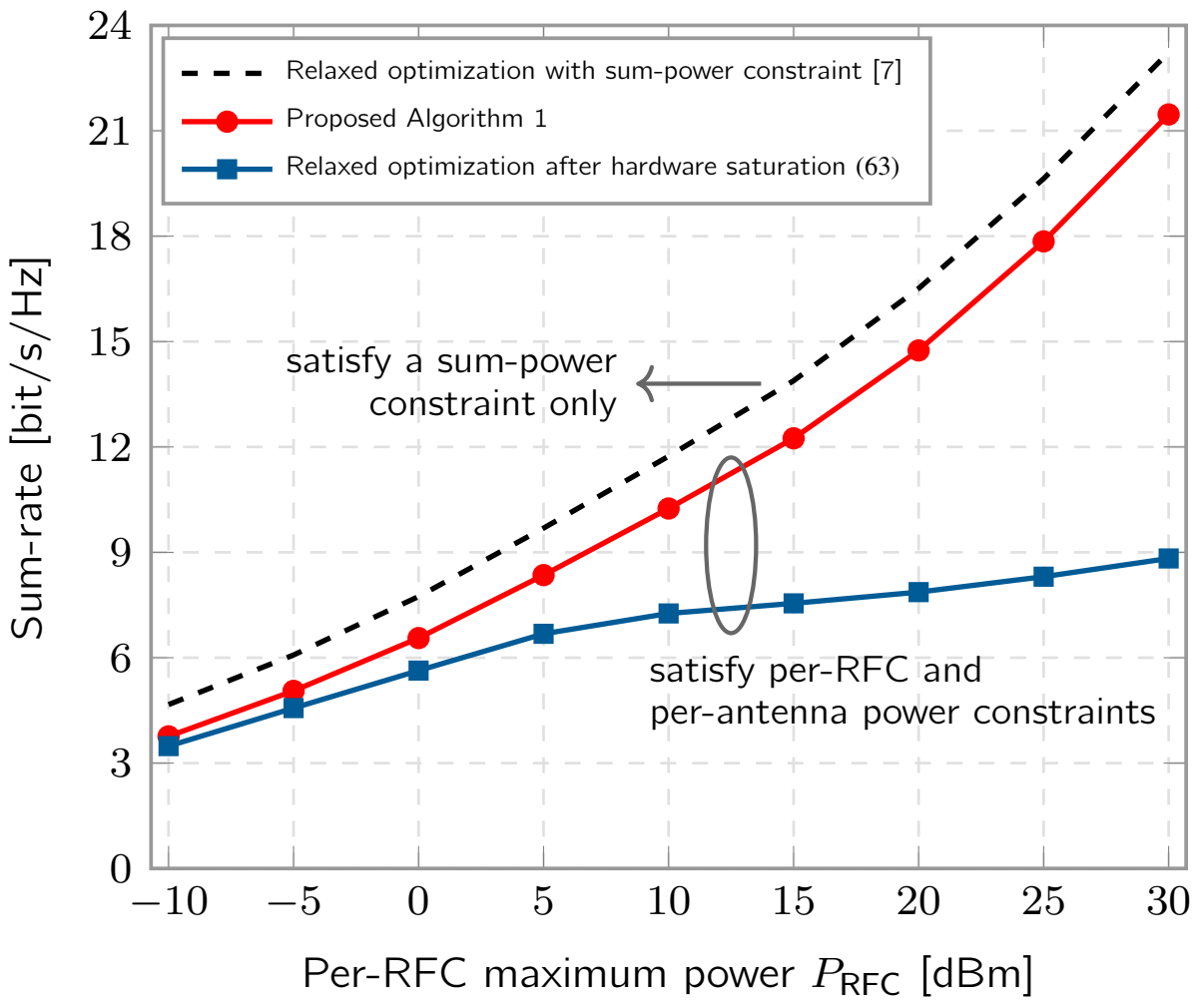

    \centering
    \include{fig_power_sweep_FC.tex}
    \vspace{-2.7em}
    \caption{Optimized sum-rate vs. transmit power for fully connected MiLAC.}
    \label{fig_A1}
\end{figure}

\begin{figure}[t]
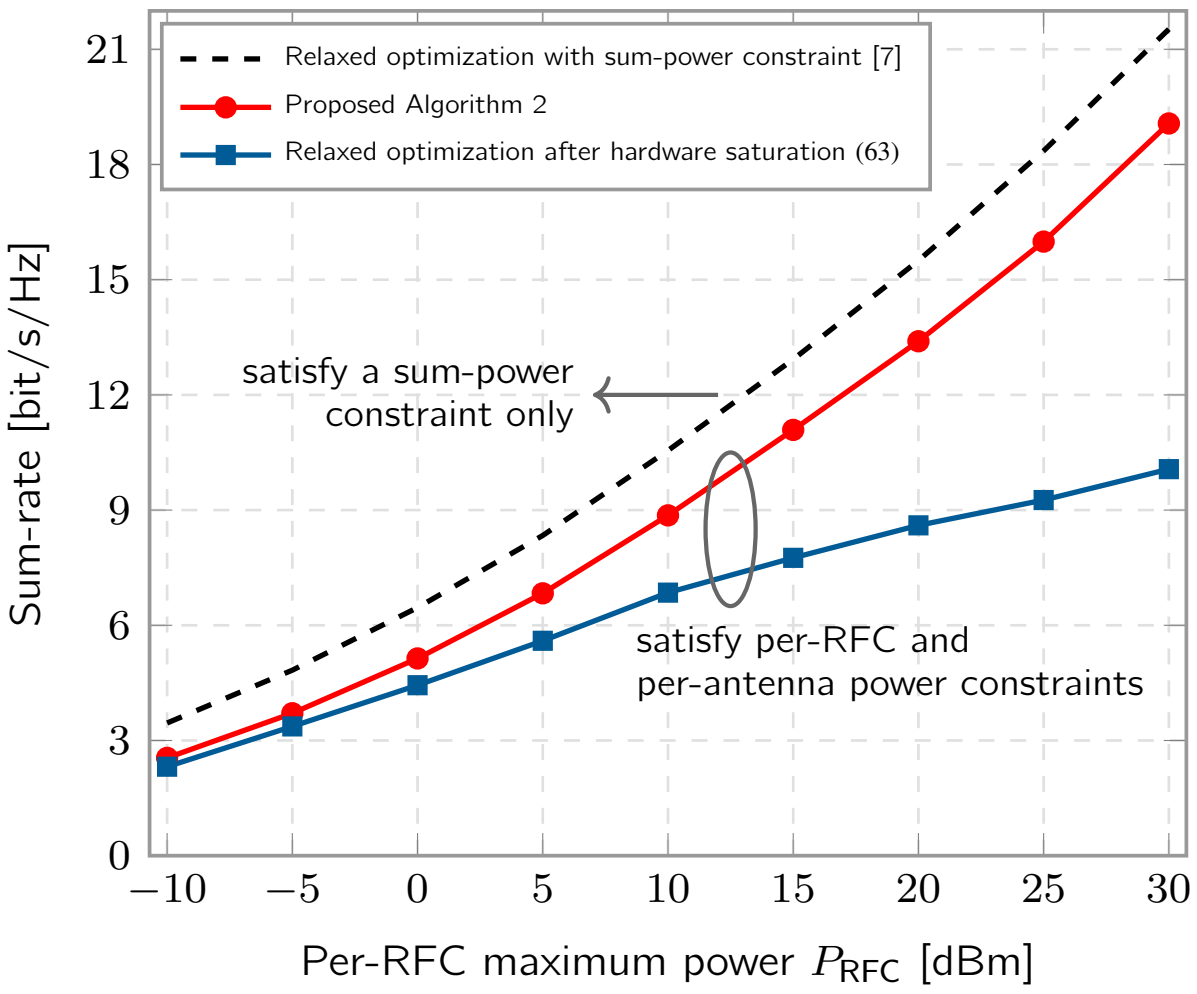

    \centering
    \include{fig_power_sweep_PC.tex}
    \vspace{-2.7em}
    \caption{Optimized sum-rate vs. transmit power for partially connected MiLAC.}
    \label{fig_A2}
\end{figure}

\subsubsection{Precoder Optimization}

We first evaluate the developed optimization algorithms. In Fig.~\ref{fig_A1} and Fig.~\ref{fig_A2}, we assess the achieved sum-rate versus the maximum per-\ac{RFC} power $P_\mathsf{RFC}$ for the fully connected and partially connected architectures, respectively.  In both settings, we compare the proposed algorithms with the relaxed sum-power-constrained optimization method in~\cite{Wu2026Microwave}, as well as its effective performance after hardware saturation as described in~\eqref{eq:HS}. It is observed that the benchmark under the sum-power constraint achieves the highest sum-rate. However, when this solution is applied to a practical system, hardware saturation may occur due to the per-\ac{RFC} and per-antenna power constraints, resulting in significant performance degradation. In both the fully connected and partially connected cases, the proposed algorithms achieve the best performance while satisfying the per-\ac{RFC} and per-antenna power constraints, demonstrating their effectiveness.

\begin{figure}[t]
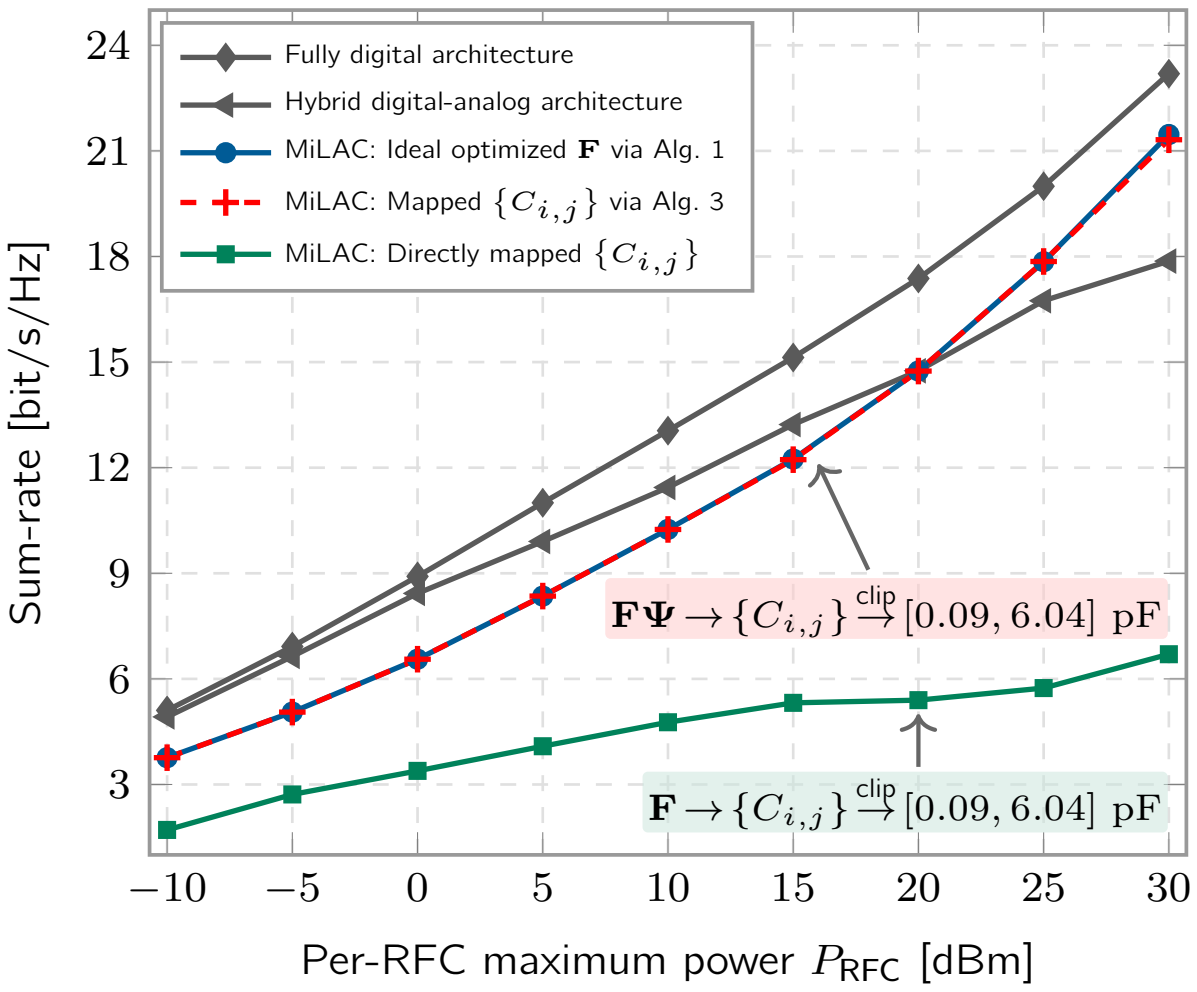

    \centering
    \include{fig_mapping.tex}
    \vspace{-2.7em}
    \caption{Comparison of MiLAC, fully digital, and hybrid digital-analog architectures under per-\ac{RFC} and per-antenna power constraints, including the impact of circuit realizability.}
    \label{fig_A4}
\end{figure}

\begin{figure}[t]
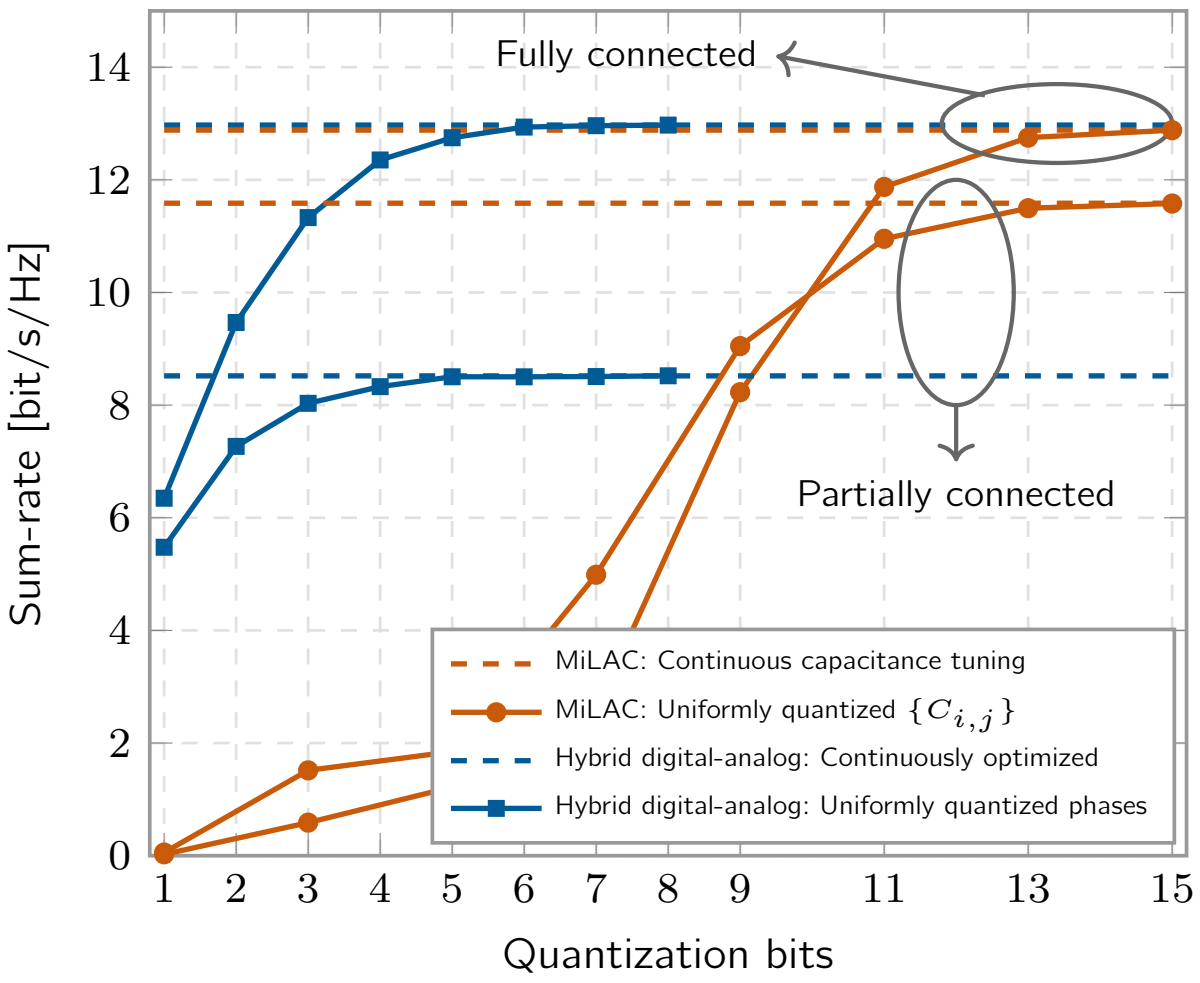

    \centering
    \include{fig_mapping_quantized.tex}
    \vspace{-2.7em}
    \caption{{Achieved sum-rate vs. quantization bits with uniform capacitance quantization for MiLAC and uniform phase quantization for the hybrid architectures at $P_\mathsf{RFC}=\unit[15]{dBm}$.}}
    \label{fig_A5}
\end{figure}

\subsubsection{Architecture Comparison}
Next, Fig.~\ref{fig_A4} compares the achieved sum-rate of MiLAC with those of fully digital and hybrid digital-analog architectures. This simulation is conducted using the fully connected structure. Under per-\ac{RFC} and per-antenna power constraints, the fully digital architecture consistently achieves the highest sum-rate. However, this architecture is generally impractical for large-scale systems due to its prohibitive hardware complexity and energy consumption. MiLAC, on the other hand, outperforms the hybrid architecture in the high-power regime but underperforms it in the low-power regime.

\subsubsection{Circuit-Level Configuration}
Figure~\ref{fig_A4} also evaluates the proposed circuit configuration mapping method. Directly mapping the optimized precoder $\Fm$ to the admittance $\{Y_{i,j}\}$ using existing theories~\cite{Wu2026Microwave} (as also outlined in Section~\ref{sec:mapping}) may result in extreme susceptance values that are not realizable by practical circuits. Our simulations show that such cases arise frequently. Specifically, unrealizable direct mappings are observed in approximately $95.11\%$ of all evaluated problem instances. By saturating these unachievable susceptance values to the boundary of $\mathcal{B}_{\mathsf{SP}}$, the resulting performance is plotted in Fig.~\ref{fig_A4} using green square markers, which shows significant performance degradation. {Clearly, the proposed column phase refinement method in Alg.~\ref{alg:phase_refine} effectively mitigates this issue, achieving performance close to that of the ideal optimized precoder with only a negligible loss.} 

\subsubsection{Quantization Effect}
{Finally, Fig.~\ref{fig_A5} evaluates finite-resolution tuning for both fully connected and partially connected architectures at $P_\mathsf{RFC}=\unit[15]{dBm}$. Each curve is averaged over 200 channel realizations. For MiLAC, each mapped capacitance $C_{i,j}$ is rounded to the nearest of $2^b$ uniformly spaced values over $[C_{\mathsf{min}},C_{\mathsf{max}}]=[0.091,6.04]~\mathrm{pF}$, with spacing $(C_{\mathsf{max}}-C_{\mathsf{min}})/(2^b-1)$. The quantized capacitances are substituted into~\eqref{eq:YSP} to reconstruct the component admittances and the implemented precoder. For each reconstructed precoder, an overall power scaling is applied to ensure the power feasibility. For the hybrid benchmark, the analog phases are uniformly quantized over $[0,2\pi)$.}

{MiLAC is sensitive to finite-resolution tuning. At 11 bits, the fully connected and partially connected MiLAC architectures achieve approximately $92.17\%$ and $94.55\%$ of their respective continuous-tuning sum-rates. Using $99\%$ recovery as a common criterion, the first tested resolutions meeting this criterion are 15 and 13 bits for the fully connected and partially connected MiLAC architectures, respectively, compared with 6 and 5 bits for the corresponding hybrid benchmarks. These results demonstrate a greater resolution requirement for MiLAC under the stated circuit configuration and tuning range.}

\section{Conclusion}\label{sec:conc}
The main conclusion of this work is that the practical value of \ac{MiLAC} cannot be judged from ideal transfer-function optimization alone. Under realistic per-\ac{RFC} and per-antenna power constraints, \ac{MiLAC} remains a competitive and in some regimes advantageous architecture, but its actual performance is governed just as much by circuit realizability as by communication-theoretic optimization. In particular, the mapping from a desirable precoder to reconfigurable admittances can be ill-conditioned, and finite-resolution tuning can become a dominant bottleneck. More generally, practical algorithm design and circuit implementation should be jointly considered rather than treated separately in future \ac{MiLAC} research.

\bibliography{references}
\bibliographystyle{IEEEtran}

\end{document}

%% file: preamble.tex
\usepackage{amsmath,amssymb,amsfonts}
\usepackage{array}
\usepackage[caption=false,font=footnotesize,labelfont=sf,textfont=sf]{subfig}
\usepackage{textcomp}
\usepackage{stfloats}
\usepackage{verbatim}
\usepackage{graphicx}
\usepackage{cite}
\usepackage{tabularx}
\usepackage{booktabs}

\def\BibTeX{{\rm B\kern-.05em{\sc i\kern-.025em b}\kern-.08em
    T\kern-.1667em\lower.7ex\hbox{E}\kern-.125emX}}

\usepackage{acronym}
\acrodef{5G}{the fifth generation}
\acrodef{MIMO}{multiple-input multiple-output}
\acrodef{SISO}{single-input single-output}
\acrodef{RF}{radio frequency}
\acrodef{RFC}{radio frequency chain}
\acrodef{LoS}{line-of-sight}
\acrodef{NLoS}{non-line-of-sight}
\acrodef{AoA}{angle-of-arrival}
\acrodef{AoD}{angle-of-departure}
\acrodef{UPA}{uniform planar array}
\acrodef{ARV}{array response vector}
\acrodef{EM}{electromagnetic}
\acrodef{MA}{movable antenna}
\acrodef{BS}{base station}
\acrodef{UE}{user equipment}
\acrodef{ERA}{electromagnetically reconfigurable antenna}
\acrodef{AWGN}{additive white Gaussian noise}
\acrodef{HFSS}{High-Frequency Structure Simulator}
\acrodef{BCD}{block coordinate descent}
\acrodef{ZF}{zero-forcing}
\acrodef{SNR}{Signal-to-Noise Ratio}
\acrodef{6G}{sixth generation}
\acrodef{3D}{three-dimensional}
\acrodef{2D}{two-dimensional}
\acrodef{RIS}{reconfigurable intelligent surface}
\acrodef{DMA}{dynamic metasurface antenna}
\acrodef{PA}{power amplifier}
\acrodef{WMMSE}{weighted sum-minimum mean-square error}
\acrodef{WSR}{weighted sum-rate}
\acrodef{GNN}{graph neural network}
\acrodef{GraphSAGE}{graph sample and aggregate}
\acrodef{w.r.t.}{with respect to}
\acrodef{MLP}{multi-layer perceptron}
\acrodef{CDF}{cumulative distribution function}
\acrodef{CSI}{channel state information}
\acrodef{i.i.d.}{independent and identically distributed}
\acrodef{NMSE}{normalized mean squared error}
\acrodef{MiLAC}{microwave linear analog computer}
\newtheorem{lemma}{\textbf{Lemma}}

\newtheorem{proposition}{\textbf{Proposition}}

\newtheorem{remark}{\textbf{Remark}}
\newtheorem{constraint}{\textbf{Constraint}}

\newenvironment{proof}{\textit{\textbf{Proof:}}}{\hfill$\square$}
\usepackage{color} 
\usepackage{tikz} 
\usepackage[american]{circuitikz}
\usepackage[utf8]{inputenc}
\usepackage{pgfplots}
\usepgfplotslibrary{statistics}
\pgfplotsset{compat=1.18}
\usepackage{tabu,longtable}
\usepackage{diagbox}
\usepackage{threeparttable}
\usepackage{makecell}
\usepackage{multirow} %
\usepackage{units} %
\usepackage{bm} %
\usepackage{amssymb} %
\input{symbol}

\usepackage{hyperref} %
\usepackage{mathrsfs} %
\usepackage{amsmath}

\usepackage{algorithm}
\usepackage{algpseudocode}%

\makeatletter
\algnewcommand{\LineComment}[1]{\Statex \hskip\ALG@thistlm \(\triangleright\) #1}
\makeatother

\usepackage{pgfplots} %
\pgfplotsset{compat=1.18} %
\usepackage{xcolor} %
\usepgfplotslibrary{fillbetween}
\usetikzlibrary{patterns}
\definecolor{profBlue}{RGB}{0,91,150} %
\definecolor{profCyan}{RGB}{0,150,170} %
\definecolor{profPurple}{RGB}{120,60,180} %
\definecolor{profOrange}{RGB}{200,90,10} %
\definecolor{profGray}{RGB}{90,90,90} %
\definecolor{profGreen}{RGB}{0,130,90} %
\definecolor{profRed}{RGB}{180,60,50} %

\definecolor{tabblue}{RGB}{31,119,180}
\definecolor{taborange}{RGB}{255,127,14}
\definecolor{tabgreen}{RGB}{44,160,44}
\definecolor{tabred}{RGB}{214,39,40}

%% file: symbol.tex
\newcommand{\TT}{\mathsf{T}}
\newcommand{\HH}{\mathsf{H}}

\newcommand{\fv}{{\bf f}}

\newcommand{\hv}{{\bf h}}

\newcommand{\pv}{{\bf p}}

\newcommand{\uv}{{\bf u}}

\newcommand{\vv}{{\bf v}}

\newcommand{\zerov}{{\bf 0}}

\newcommand{\Am}{{\bf A}}
\newcommand{\Bm}{{\bf B}}
\newcommand{\Cm}{{\bf C}}

\newcommand{\Fm}{{\bf F}}

\newcommand{\Hm}{{\bf H}}
\newcommand{\Id}{{\bf I}}

\newcommand{\Sm}{{\bf S}}

\newcommand{\Vm}{{\bf V}}

\newcommand{\Ym}{{\bf Y}}
\newcommand{\Zm}{{\bf Z}}

\newcommand{\lambdav}{\ensuremath{\bm{\lambda}}}

\newcommand{\Psim}{\ensuremath{\bm{\Psi}}}

%% file: fig_circuits.tex
\renewcommand{\sfdefault}{cmbr} %
\newcommand{\ttk}[1]{\footnotesize\textsf{#1}} %

\pgfplotsset{
    every axis/.append style={
        label style={font=\sffamily\footnotesize}, %
        legend style={font=\sffamily\footnotesize}, %
        tick label style={font=\sffamily\footnotesize} %
    }
}

\begin{tikzpicture}
\begin{axis}[%
    width=2.7in, height=2.2in, scale only axis,
    xmin=0, xmax=8, ymin=-1, ymax=1,
    xlabel={Tunable Capacitance $C_{i,j}$ [pF]}, 
    ylabel={Susceptance $B_{i,j}$ [S]}, 
    xtick={0,1,2,3,4,5,6,7,8},
    ytick={-1,-0.75,-0.50,-0.25,0,0.25,0.50,0.75,1},
    axis line style={line width=0.7pt, draw=black!40},
    axis background/.style={fill=white},
    xmajorgrids=true,
    ymajorgrids=true,
    grid style={dashed, line width=0.5pt, draw=black!12},
    legend style={
        at={(0.9835,0.02)},
        anchor=south east,
        legend cell align=left,
        align=left,
        fill=white,
        draw=black!40,
        line width=0.7pt,
        font=\sffamily\tiny}
]
\path[fill=black!20, draw=none, fill opacity=0.35]
    (axis cs:0.091,-1) rectangle (axis cs:6.04,1);
\addlegendimage{area legend, draw opacity=0, fill=black!20, fill opacity=0.45}
\addlegendentry{Capacitance tuning range}

\addplot[line width=1pt,
    mark=square*,
    mark repeat=31, 
    mark size=1.1pt,
    color=profGreen,] table[row sep=crcr]{%
0.091000	0.002062\\
0.105910	0.002411\\
0.120820	0.002765\\
0.135729	0.003122\\
0.150639	0.003482\\
0.165549	0.003846\\
0.180459	0.004214\\
0.195368	0.004585\\
0.210278	0.004961\\
0.225188	0.005340\\
0.240098	0.005723\\
0.255008	0.006111\\
0.269917	0.006502\\
0.284827	0.006897\\
0.299737	0.007297\\
0.314647	0.007701\\
0.329556	0.008109\\
0.344466	0.008522\\
0.359376	0.008939\\
0.374286	0.009361\\
0.389195	0.009788\\
0.404105	0.010219\\
0.419015	0.010655\\
0.433925	0.011096\\
0.448835	0.011541\\
0.463744	0.011992\\
0.478654	0.012448\\
0.493564	0.012909\\
0.508474	0.013376\\
0.523383	0.013848\\
0.538293	0.014325\\
0.553203	0.014808\\
0.568113	0.015297\\
0.583023	0.015791\\
0.597932	0.016292\\
0.612842	0.016798\\
0.627752	0.017310\\
0.642662	0.017829\\
0.657571	0.018354\\
0.672481	0.018885\\
0.687391	0.019423\\
0.702301	0.019968\\
0.717211	0.020520\\
0.732120	0.021078\\
0.747030	0.021644\\
0.761940	0.022216\\
0.776850	0.022797\\
0.791759	0.023384\\
0.806669	0.023979\\
0.821579	0.024582\\
0.836489	0.025193\\
0.851398	0.025812\\
0.866308	0.026440\\
0.881218	0.027076\\
0.896128	0.027720\\
0.911038	0.028373\\
0.925947	0.029035\\
0.940857	0.029707\\
0.955767	0.030387\\
0.970677	0.031077\\
0.985586	0.031777\\
1.000496	0.032487\\
1.015406	0.033207\\
1.030316	0.033937\\
1.045226	0.034678\\
1.060135	0.035430\\
1.075045	0.036193\\
1.089955	0.036967\\
1.104865	0.037753\\
1.119774	0.038550\\
1.134684	0.039360\\
1.149594	0.040182\\
1.164504	0.041016\\
1.179414	0.041864\\
1.194323	0.042725\\
1.209233	0.043600\\
1.224143	0.044488\\
1.239053	0.045391\\
1.253962	0.046308\\
1.268872	0.047240\\
1.283782	0.048187\\
1.298692	0.049150\\
1.313602	0.050130\\
1.328511	0.051125\\
1.343421	0.052138\\
1.358331	0.053168\\
1.373241	0.054216\\
1.388150	0.055282\\
1.403060	0.056366\\
1.417970	0.057470\\
1.432880	0.058594\\
1.447789	0.059738\\
1.462699	0.060903\\
1.477609	0.062089\\
1.492519	0.063297\\
1.507429	0.064528\\
1.522338	0.065782\\
1.537248	0.067060\\
1.552158	0.068363\\
1.567068	0.069691\\
1.581977	0.071045\\
1.596887	0.072426\\
1.611797	0.073834\\
1.626707	0.075271\\
1.641617	0.076738\\
1.656526	0.078235\\
1.671436	0.079763\\
1.686346	0.081323\\
1.701256	0.082916\\
1.716165	0.084544\\
1.731075	0.086208\\
1.745985	0.087908\\
1.760895	0.089645\\
1.775805	0.091422\\
1.790714	0.093240\\
1.805624	0.095099\\
1.820534	0.097002\\
1.835444	0.098949\\
1.850353	0.100943\\
1.865263	0.102985\\
1.880173	0.105077\\
1.895083	0.107221\\
1.909992	0.109419\\
1.924902	0.111672\\
1.939812	0.113983\\
1.954722	0.116355\\
1.969632	0.118789\\
1.984541	0.121288\\
1.999451	0.123854\\
2.014361	0.126492\\
2.029271	0.129202\\
2.044180	0.131989\\
2.059090	0.134857\\
2.074000	0.137807\\
2.088910	0.140844\\
2.103820	0.143973\\
2.118729	0.147196\\
2.133639	0.150519\\
2.148549	0.153946\\
2.163459	0.157482\\
2.178368	0.161133\\
2.193278	0.164903\\
2.208188	0.168800\\
2.223098	0.172829\\
2.238008	0.176998\\
2.252917	0.181313\\
2.267827	0.185783\\
2.282737	0.190416\\
2.297647	0.195221\\
2.312556	0.200208\\
2.327466	0.205388\\
2.342376	0.210772\\
2.357286	0.216371\\
2.372195	0.222201\\
2.387105	0.228274\\
2.402015	0.234606\\
2.416925	0.241215\\
2.431835	0.248119\\
2.446744	0.255338\\
2.461654	0.262894\\
2.476564	0.270812\\
2.491474	0.279117\\
2.506383	0.287840\\
2.521293	0.297012\\
2.536203	0.306670\\
2.551113	0.316852\\
2.566023	0.327602\\
2.580932	0.338971\\
2.595842	0.351011\\
2.610752	0.363786\\
2.625662	0.377364\\
2.640571	0.391823\\
2.655481	0.407252\\
2.670391	0.423751\\
2.685301	0.441438\\
2.700211	0.460443\\
2.715120	0.480921\\
2.730030	0.503049\\
2.744940	0.527036\\
2.759850	0.553126\\
2.774759	0.581608\\
2.789669	0.612826\\
2.804579	0.647196\\
2.819489	0.685219\\
2.834398	0.727512\\
2.849308	0.774835\\
2.864218	0.828143\\
2.879128	0.888648\\
2.894038	0.957912\\
};
\addlegendentry{Series LC}

\addplot[line width=1pt,
    mark=triangle*,
    mark repeat=66, 
    mark size=1.6pt,
    color=profBlue] table[row sep=crcr]{%
0.091000	-0.066171\\
0.105910	-0.065843\\
0.120820	-0.065516\\
0.135729	-0.065188\\
0.150639	-0.064860\\
0.165549	-0.064532\\
0.180459	-0.064204\\
0.195368	-0.063876\\
0.210278	-0.063548\\
0.225188	-0.063220\\
0.240098	-0.062893\\
0.255008	-0.062565\\
0.269917	-0.062237\\
0.284827	-0.061909\\
0.299737	-0.061581\\
0.314647	-0.061253\\
0.329556	-0.060925\\
0.344466	-0.060597\\
0.359376	-0.060269\\
0.374286	-0.059942\\
0.389195	-0.059614\\
0.404105	-0.059286\\
0.419015	-0.058958\\
0.433925	-0.058630\\
0.448835	-0.058302\\
0.463744	-0.057974\\
0.478654	-0.057646\\
0.493564	-0.057319\\
0.508474	-0.056991\\
0.523383	-0.056663\\
0.538293	-0.056335\\
0.553203	-0.056007\\
0.568113	-0.055679\\
0.583023	-0.055351\\
0.597932	-0.055023\\
0.612842	-0.054695\\
0.627752	-0.054368\\
0.642662	-0.054040\\
0.657571	-0.053712\\
0.672481	-0.053384\\
0.687391	-0.053056\\
0.702301	-0.052728\\
0.717211	-0.052400\\
0.732120	-0.052072\\
0.747030	-0.051745\\
0.761940	-0.051417\\
0.776850	-0.051089\\
0.791759	-0.050761\\
0.806669	-0.050433\\
0.821579	-0.050105\\
0.836489	-0.049777\\
0.851398	-0.049449\\
0.866308	-0.049121\\
0.881218	-0.048794\\
0.896128	-0.048466\\
0.911038	-0.048138\\
0.925947	-0.047810\\
0.940857	-0.047482\\
0.955767	-0.047154\\
0.970677	-0.046826\\
0.985586	-0.046498\\
1.000496	-0.046170\\
1.015406	-0.045843\\
1.030316	-0.045515\\
1.045226	-0.045187\\
1.060135	-0.044859\\
1.075045	-0.044531\\
1.089955	-0.044203\\
1.104865	-0.043875\\
1.119774	-0.043547\\
1.134684	-0.043220\\
1.149594	-0.042892\\
1.164504	-0.042564\\
1.179414	-0.042236\\
1.194323	-0.041908\\
1.209233	-0.041580\\
1.224143	-0.041252\\
1.239053	-0.040924\\
1.253962	-0.040596\\
1.268872	-0.040269\\
1.283782	-0.039941\\
1.298692	-0.039613\\
1.313602	-0.039285\\
1.328511	-0.038957\\
1.343421	-0.038629\\
1.358331	-0.038301\\
1.373241	-0.037973\\
1.388150	-0.037646\\
1.403060	-0.037318\\
1.417970	-0.036990\\
1.432880	-0.036662\\
1.447789	-0.036334\\
1.462699	-0.036006\\
1.477609	-0.035678\\
1.492519	-0.035350\\
1.507429	-0.035022\\
1.522338	-0.034695\\
1.537248	-0.034367\\
1.552158	-0.034039\\
1.567068	-0.033711\\
1.581977	-0.033383\\
1.596887	-0.033055\\
1.611797	-0.032727\\
1.626707	-0.032399\\
1.641617	-0.032072\\
1.656526	-0.031744\\
1.671436	-0.031416\\
1.686346	-0.031088\\
1.701256	-0.030760\\
1.716165	-0.030432\\
1.731075	-0.030104\\
1.745985	-0.029776\\
1.760895	-0.029448\\
1.775805	-0.029121\\
1.790714	-0.028793\\
1.805624	-0.028465\\
1.820534	-0.028137\\
1.835444	-0.027809\\
1.850353	-0.027481\\
1.865263	-0.027153\\
1.880173	-0.026825\\
1.895083	-0.026498\\
1.909992	-0.026170\\
1.924902	-0.025842\\
1.939812	-0.025514\\
1.954722	-0.025186\\
1.969632	-0.024858\\
1.984541	-0.024530\\
1.999451	-0.024202\\
2.014361	-0.023874\\
2.029271	-0.023547\\
2.044180	-0.023219\\
2.059090	-0.022891\\
2.074000	-0.022563\\
2.088910	-0.022235\\
2.103820	-0.021907\\
2.118729	-0.021579\\
2.133639	-0.021251\\
2.148549	-0.020924\\
2.163459	-0.020596\\
2.178368	-0.020268\\
2.193278	-0.019940\\
2.208188	-0.019612\\
2.223098	-0.019284\\
2.238008	-0.018956\\
2.252917	-0.018628\\
2.267827	-0.018300\\
2.282737	-0.017973\\
2.297647	-0.017645\\
2.312556	-0.017317\\
2.327466	-0.016989\\
2.342376	-0.016661\\
2.357286	-0.016333\\
2.372195	-0.016005\\
2.387105	-0.015677\\
2.402015	-0.015349\\
2.416925	-0.015022\\
2.431835	-0.014694\\
2.446744	-0.014366\\
2.461654	-0.014038\\
2.476564	-0.013710\\
2.491474	-0.013382\\
2.506383	-0.013054\\
2.521293	-0.012726\\
2.536203	-0.012399\\
2.551113	-0.012071\\
2.566023	-0.011743\\
2.580932	-0.011415\\
2.595842	-0.011087\\
2.610752	-0.010759\\
2.625662	-0.010431\\
2.640571	-0.010103\\
2.655481	-0.009775\\
2.670391	-0.009448\\
2.685301	-0.009120\\
2.700211	-0.008792\\
2.715120	-0.008464\\
2.730030	-0.008136\\
2.744940	-0.007808\\
2.759850	-0.007480\\
2.774759	-0.007152\\
2.789669	-0.006825\\
2.804579	-0.006497\\
2.819489	-0.006169\\
2.834398	-0.005841\\
2.849308	-0.005513\\
2.864218	-0.005185\\
2.879128	-0.004857\\
2.894038	-0.004529\\
2.908947	-0.004201\\
2.923857	-0.003874\\
2.938767	-0.003546\\
2.953677	-0.003218\\
2.968586	-0.002890\\
2.983496	-0.002562\\
2.998406	-0.002234\\
3.013316	-0.001906\\
3.028226	-0.001578\\
3.043135	-0.001251\\
3.058045	-0.000923\\
3.072955	-0.000595\\
3.087865	-0.000267\\
3.102774	0.000061\\
3.117684	0.000389\\
3.132594	0.000717\\
3.147504	0.001045\\
3.162414	0.001373\\
3.177323	0.001700\\
3.192233	0.002028\\
3.207143	0.002356\\
3.222053	0.002684\\
3.236962	0.003012\\
3.251872	0.003340\\
3.266782	0.003668\\
3.281692	0.003996\\
3.296602	0.004323\\
3.311511	0.004651\\
3.326421	0.004979\\
3.341331	0.005307\\
3.356241	0.005635\\
3.371150	0.005963\\
3.386060	0.006291\\
3.400970	0.006619\\
3.415880	0.006947\\
3.430789	0.007274\\
3.445699	0.007602\\
3.460609	0.007930\\
3.475519	0.008258\\
3.490429	0.008586\\
3.505338	0.008914\\
3.520248	0.009242\\
3.535158	0.009570\\
3.550068	0.009898\\
3.564977	0.010225\\
3.579887	0.010553\\
3.594797	0.010881\\
3.609707	0.011209\\
3.624617	0.011537\\
3.639526	0.011865\\
3.654436	0.012193\\
3.669346	0.012521\\
3.684256	0.012848\\
3.699165	0.013176\\
3.714075	0.013504\\
3.728985	0.013832\\
3.743895	0.014160\\
3.758805	0.014488\\
3.773714	0.014816\\
3.788624	0.015144\\
3.803534	0.015472\\
3.818444	0.015799\\
3.833353	0.016127\\
3.848263	0.016455\\
3.863173	0.016783\\
3.878083	0.017111\\
3.892992	0.017439\\
3.907902	0.017767\\
3.922812	0.018095\\
3.937722	0.018422\\
3.952632	0.018750\\
3.967541	0.019078\\
3.982451	0.019406\\
3.997361	0.019734\\
4.012271	0.020062\\
4.027180	0.020390\\
4.042090	0.020718\\
4.057000	0.021046\\
4.071910	0.021373\\
4.086820	0.021701\\
4.101729	0.022029\\
4.116639	0.022357\\
4.131549	0.022685\\
4.146459	0.023013\\
4.161368	0.023341\\
4.176278	0.023669\\
4.191188	0.023996\\
4.206098	0.024324\\
4.221008	0.024652\\
4.235917	0.024980\\
4.250827	0.025308\\
4.265737	0.025636\\
4.280647	0.025964\\
4.295556	0.026292\\
4.310466	0.026620\\
4.325376	0.026947\\
4.340286	0.027275\\
4.355195	0.027603\\
4.370105	0.027931\\
4.385015	0.028259\\
4.399925	0.028587\\
4.414835	0.028915\\
4.429744	0.029243\\
4.444654	0.029570\\
4.459564	0.029898\\
4.474474	0.030226\\
4.489383	0.030554\\
4.504293	0.030882\\
4.519203	0.031210\\
4.534113	0.031538\\
4.549023	0.031866\\
4.563932	0.032194\\
4.578842	0.032521\\
4.593752	0.032849\\
4.608662	0.033177\\
4.623571	0.033505\\
4.638481	0.033833\\
4.653391	0.034161\\
4.668301	0.034489\\
4.683211	0.034817\\
4.698120	0.035145\\
4.713030	0.035472\\
4.727940	0.035800\\
4.742850	0.036128\\
4.757759	0.036456\\
4.772669	0.036784\\
4.787579	0.037112\\
4.802489	0.037440\\
4.817398	0.037768\\
4.832308	0.038095\\
4.847218	0.038423\\
4.862128	0.038751\\
4.877038	0.039079\\
4.891947	0.039407\\
4.906857	0.039735\\
4.921767	0.040063\\
4.936677	0.040391\\
4.951586	0.040719\\
4.966496	0.041046\\
4.981406	0.041374\\
4.996316	0.041702\\
5.011226	0.042030\\
5.026135	0.042358\\
5.041045	0.042686\\
5.055955	0.043014\\
5.070865	0.043342\\
5.085774	0.043669\\
5.100684	0.043997\\
5.115594	0.044325\\
5.130504	0.044653\\
5.145414	0.044981\\
5.160323	0.045309\\
5.175233	0.045637\\
5.190143	0.045965\\
5.205053	0.046293\\
5.219962	0.046620\\
5.234872	0.046948\\
5.249782	0.047276\\
5.264692	0.047604\\
5.279602	0.047932\\
5.294511	0.048260\\
5.309421	0.048588\\
5.324331	0.048916\\
5.339241	0.049243\\
5.354150	0.049571\\
5.369060	0.049899\\
5.383970	0.050227\\
5.398880	0.050555\\
5.413789	0.050883\\
5.428699	0.051211\\
5.443609	0.051539\\
5.458519	0.051867\\
5.473429	0.052194\\
5.488338	0.052522\\
5.503248	0.052850\\
5.518158	0.053178\\
5.533068	0.053506\\
5.547977	0.053834\\
5.562887	0.054162\\
5.577797	0.054490\\
5.592707	0.054817\\
5.607617	0.055145\\
5.622526	0.055473\\
5.637436	0.055801\\
5.652346	0.056129\\
5.667256	0.056457\\
5.682165	0.056785\\
5.697075	0.057113\\
5.711985	0.057441\\
5.726895	0.057768\\
5.741805	0.058096\\
5.756714	0.058424\\
5.771624	0.058752\\
5.786534	0.059080\\
5.801444	0.059408\\
5.816353	0.059736\\
5.831263	0.060064\\
5.846173	0.060391\\
5.861083	0.060719\\
5.875992	0.061047\\
5.890902	0.061375\\
5.905812	0.061703\\
5.920722	0.062031\\
5.935632	0.062359\\
5.950541	0.062687\\
5.965451	0.063015\\
5.980361	0.063342\\
5.995271	0.063670\\
6.010180	0.063998\\
6.025090	0.064326\\
6.040000	0.064654\\
};
\addlegendentry{Parallel LC}

\addplot[line width=1pt,
    mark=*,
    mark repeat=66, 
    mark size=1.3pt,
    color=profRed] table[row sep=crcr]{%
0.091000	-0.275245903\\
0.105910	-0.274908606\\
0.120820	-0.274569849\\
0.135729	-0.274229644\\
0.150639	-0.273887938\\
0.165549	-0.273544743\\
0.180459	-0.273200050\\
0.195368	-0.272853871\\
0.210278	-0.272506150\\
0.225188	-0.272156902\\
0.240098	-0.271806114\\
0.255008	-0.271453778\\
0.269917	-0.271099907\\
0.284827	-0.270744443\\
0.299737	-0.270387399\\
0.314647	-0.270028765\\
0.329556	-0.269668554\\
0.344466	-0.269306707\\
0.359376	-0.268943237\\
0.374286	-0.268578134\\
0.389195	-0.268211411\\
0.404105	-0.267843008\\
0.419015	-0.267472938\\
0.433925	-0.267101189\\
0.448835	-0.266727751\\
0.463744	-0.266352637\\
0.478654	-0.265975784\\
0.493564	-0.265597208\\
0.508474	-0.265216894\\
0.523383	-0.264834858\\
0.538293	-0.264451035\\
0.553203	-0.264065440\\
0.568113	-0.263678060\\
0.583023	-0.263288882\\
0.597932	-0.262897920\\
0.612842	-0.262505110\\
0.627752	-0.262110464\\
0.642662	-0.261713969\\
0.657571	-0.261315640\\
0.672481	-0.260915410\\
0.687391	-0.260513291\\
0.702301	-0.260109272\\
0.717211	-0.259703338\\
0.732120	-0.259295503\\
0.747030	-0.258885698\\
0.761940	-0.258473938\\
0.776850	-0.258060207\\
0.791759	-0.257644520\\
0.806669	-0.257226807\\
0.821579	-0.256807081\\
0.836489	-0.256385327\\
0.851398	-0.255961559\\
0.866308	-0.255535706\\
0.881218	-0.255107780\\
0.896128	-0.254677767\\
0.911038	-0.254245652\\
0.925947	-0.253811447\\
0.940857	-0.253375080\\
0.955767	-0.252936563\\
0.970677	-0.252495881\\
0.985586	-0.252053047\\
1.000496	-0.251607985\\
1.015406	-0.251160709\\
1.030316	-0.250711203\\
1.045226	-0.250259449\\
1.060135	-0.249805462\\
1.075045	-0.249349162\\
1.089955	-0.248890564\\
1.104865	-0.248429650\\
1.119774	-0.247966433\\
1.134684	-0.247500834\\
1.149594	-0.247032866\\
1.164504	-0.246562510\\
1.179414	-0.246089748\\
1.194323	-0.245614593\\
1.209233	-0.245136964\\
1.224143	-0.244656873\\
1.239053	-0.244174302\\
1.253962	-0.243689262\\
1.268872	-0.243201670\\
1.283782	-0.242711539\\
1.298692	-0.242218848\\
1.313602	-0.241723578\\
1.328511	-0.241225742\\
1.343421	-0.240725252\\
1.358331	-0.240222121\\
1.373241	-0.239716328\\
1.388150	-0.239207886\\
1.403060	-0.238696705\\
1.417970	-0.238182799\\
1.432880	-0.237666144\\
1.447789	-0.237146754\\
1.462699	-0.236624537\\
1.477609	-0.236099504\\
1.492519	-0.235571634\\
1.507429	-0.235040903\\
1.522338	-0.234507323\\
1.537248	-0.233970800\\
1.552158	-0.233431345\\
1.567068	-0.232888935\\
1.581977	-0.232343580\\
1.596887	-0.231795185\\
1.611797	-0.231243760\\
1.626707	-0.230689280\\
1.641617	-0.230131719\\
1.656526	-0.229571091\\
1.671436	-0.229007292\\
1.686346	-0.228440336\\
1.701256	-0.227870194\\
1.716165	-0.227296879\\
1.731075	-0.226720286\\
1.745985	-0.226140427\\
1.760895	-0.225557273\\
1.775805	-0.224970797\\
1.790714	-0.224381009\\
1.805624	-0.223787801\\
1.820534	-0.223191185\\
1.835444	-0.222591129\\
1.850353	-0.221987647\\
1.865263	-0.221380625\\
1.880173	-0.220770074\\
1.895083	-0.220155963\\
1.909992	-0.219538303\\
1.924902	-0.218916978\\
1.939812	-0.218291999\\
1.954722	-0.217663333\\
1.969632	-0.217030947\\
1.984541	-0.216394851\\
1.999451	-0.215754926\\
2.014361	-0.215111181\\
2.029271	-0.214463581\\
2.044180	-0.213812136\\
2.059090	-0.213156723\\
2.074000	-0.212497349\\
2.088910	-0.211833980\\
2.103820	-0.211166578\\
2.118729	-0.210495152\\
2.133639	-0.209819575\\
2.148549	-0.209139852\\
2.163459	-0.208455948\\
2.178368	-0.207767868\\
2.193278	-0.207075481\\
2.208188	-0.206378794\\
2.223098	-0.205677767\\
2.238008	-0.204972358\\
2.252917	-0.204262575\\
2.267827	-0.203548280\\
2.282737	-0.202829478\\
2.297647	-0.202106128\\
2.312556	-0.201378234\\
2.327466	-0.200645654\\
2.342376	-0.199908395\\
2.357286	-0.199166409\\
2.372195	-0.198419702\\
2.387105	-0.197668128\\
2.402015	-0.196911689\\
2.416925	-0.196150339\\
2.431835	-0.195384029\\
2.446744	-0.194612762\\
2.461654	-0.193836386\\
2.476564	-0.193054903\\
2.491474	-0.192268262\\
2.506383	-0.191476465\\
2.521293	-0.190679354\\
2.536203	-0.189876928\\
2.551113	-0.189069136\\
2.566023	-0.188255923\\
2.580932	-0.187437288\\
2.595842	-0.186613068\\
2.610752	-0.185783260\\
2.625662	-0.184947807\\
2.640571	-0.184106709\\
2.655481	-0.183259793\\
2.670391	-0.182407057\\
2.685301	-0.181548440\\
2.700211	-0.180683881\\
2.715120	-0.179813378\\
2.730030	-0.178936749\\
2.744940	-0.178053991\\
2.759850	-0.177165039\\
2.774759	-0.176269887\\
2.789669	-0.175368349\\
2.804579	-0.174460417\\
2.819489	-0.173546023\\
2.834398	-0.172625161\\
2.849308	-0.171697635\\
2.864218	-0.170763437\\
2.879128	-0.169822494\\
2.894038	-0.168874734\\
2.908947	-0.167920145\\
2.923857	-0.166958524\\
2.938767	-0.165989859\\
2.953677	-0.165014072\\
2.968586	-0.164031150\\
2.983496	-0.163040881\\
2.998406	-0.162043251\\
3.013316	-0.161038175\\
3.028226	-0.160025572\\
3.043135	-0.159005423\\
3.058045	-0.157977508\\
3.072955	-0.156941806\\
3.087865	-0.155898228\\
3.102774	-0.154846755\\
3.117684	-0.153787154\\
3.132594	-0.152719403\\
3.147504	-0.151643408\\
3.162414	-0.150559072\\
3.177323	-0.149466371\\
3.192233	-0.148365061\\
3.207143	-0.147255114\\
3.222053	-0.146136427\\
3.236962	-0.145008973\\
3.251872	-0.143872496\\
3.266782	-0.142726964\\
3.281692	-0.141572269\\
3.296602	-0.140408299\\
3.311511	-0.139235022\\
3.326421	-0.138052166\\
3.341331	-0.136859694\\
3.356241	-0.135657489\\
3.371150	-0.134445511\\
3.386060	-0.133223477\\
3.400970	-0.131991345\\
3.415880	-0.130748988\\
3.430789	-0.129496363\\
3.445699	-0.128233172\\
3.460609	-0.126959367\\
3.475519	-0.125674813\\
3.490429	-0.124379374\\
3.505338	-0.123072998\\
3.520248	-0.121755370\\
3.535158	-0.120426432\\
3.550068	-0.119086039\\
3.564977	-0.117734132\\
3.579887	-0.116370380\\
3.594797	-0.114994718\\
3.609707	-0.113606989\\
3.624617	-0.112207035\\
3.639526	-0.110794787\\
3.654436	-0.109369892\\
3.669346	-0.107932276\\
3.684256	-0.106481767\\
3.699165	-0.105018290\\
3.714075	-0.103541471\\
3.728985	-0.102051228\\
3.743895	-0.100547376\\
3.758805	-0.099029728\\
3.773714	-0.097498197\\
3.788624	-0.095952382\\
3.803534	-0.094392190\\
3.818444	-0.092817417\\
3.833353	-0.091227966\\
3.848263	-0.089623413\\
3.863173	-0.088003653\\
3.878083	-0.086368468\\
3.892992	-0.084717748\\
3.907902	-0.083051045\\
3.922812	-0.081368241\\
3.937722	-0.079669099\\
3.952632	-0.077953382\\
3.967541	-0.076220962\\
3.982451	-0.074471359\\
3.997361	-0.072704434\\
4.012271	-0.070919929\\
4.027180	-0.069117702\\
4.042090	-0.067297242\\
4.057000	-0.065458396\\
4.071910	-0.063600882\\
4.086820	-0.061724416\\
4.101729	-0.059828833\\
4.116639	-0.057913582\\
4.131549	-0.055978485\\
4.146459	-0.054023233\\
4.161368	-0.052047642\\
4.176278	-0.050051124\\
4.191188	-0.048033481\\
4.206098	-0.045994375\\
4.221008	-0.043933462\\
4.235917	-0.041850532\\
4.250827	-0.039744945\\
4.265737	-0.037616473\\
4.280647	-0.035464741\\
4.295556	-0.033289513\\
4.310466	-0.031090104\\
4.325376	-0.028866260\\
4.340286	-0.026617570\\
4.355195	-0.024343771\\
4.370105	-0.022044127\\
4.385015	-0.019718354\\
4.399925	-0.017366003\\
4.414835	-0.014986615\\
4.429744	-0.012579886\\
4.444654	-0.010145012\\
4.459564	-0.007681662\\
4.474474	-0.005189335\\
4.489383	-0.002667685\\
4.504293	-0.000115849\\
4.519203	0.002466545\\
4.534113	0.005080049\\
4.549023	0.007725229\\
4.563932	0.010402483\\
4.578842	0.013112764\\
4.593752	0.015856502\\
4.608662	0.018634320\\
4.623571	0.021446667\\
4.638481	0.024294576\\
4.653391	0.027178531\\
4.668301	0.030099220\\
4.683211	0.033057349\\
4.698120	0.036053442\\
4.713030	0.039088643\\
4.727940	0.042163515\\
4.742850	0.045278842\\
4.757759	0.048435214\\
4.772669	0.051633879\\
4.787579	0.054875474\\
4.802489	0.058160870\\
4.817398	0.061490734\\
4.832308	0.064866433\\
4.847218	0.068288688\\
4.862128	0.071758469\\
4.877038	0.075276772\\
4.891947	0.078844382\\
4.906857	0.082462831\\
4.921767	0.086132966\\
4.936677	0.089855902\\
4.951586	0.093632532\\
4.966496	0.097464544\\
4.981406	0.101352902\\
4.996316	0.105298857\\
5.011226	0.109303700\\
5.026135	0.113368484\\
5.041045	0.117495122\\
5.055955	0.121684754\\
5.070865	0.125938833\\
5.085774	0.130258566\\
5.100684	0.134646078\\
5.115594	0.139102675\\
5.130504	0.143630002\\
5.145414	0.148229756\\
5.160323	0.152903374\\
5.175233	0.157653291\\
5.190143	0.162481064\\
5.205053	0.167388624\\
5.219962	0.172377627\\
5.234872	0.177450804\\
5.249782	0.182609954\\
5.264692	0.187857282\\
5.279602	0.193195068\\
5.294511	0.198625303\\
5.309421	0.204151158\\
5.324331	0.209774801\\
5.339241	0.215498851\\
5.354150	0.221325626\\
5.369060	0.227258720\\
5.383970	0.233300660\\
5.398880	0.239454470\\
5.413789	0.245722862\\
5.428699	0.252109929\\
5.443609	0.258618635\\
5.458519	0.265252487\\
5.473429	0.272015130\\
5.488338	0.278909884\\
5.503248	0.285941610\\
5.518158	0.293113947\\
5.533068	0.300431153\\
5.547977	0.307897157\\
5.562887	0.315517577\\
5.577797	0.323296727\\
5.592707	0.331239618\\
5.607617	0.339351474\\
5.622526	0.347637184\\
5.637436	0.356103545\\
5.652346	0.364755944\\
5.667256	0.373600580\\
5.682165	0.382643319\\
5.697075	0.391892147\\
5.711985	0.401353548\\
5.726895	0.411034935\\
5.741805	0.420944072\\
5.756714	0.431088403\\
5.771624	0.441477811\\
5.786534	0.452120563\\
5.801444	0.463026042\\
5.816353	0.474203337\\
5.831263	0.485664297\\
5.846173	0.497419059\\
5.861083	0.509479069\\
5.875992	0.521855532\\
5.890902	0.534562795\\
5.905812	0.547613414\\
5.920722	0.561021495\\
5.935632	0.574801930\\
5.950541	0.588969484\\
5.965451	0.603542684\\
5.980361	0.618538185\\
5.995271	0.633974613\\
6.010180	0.649870623\\
6.025090	0.666249279\\
6.040000	0.683131754\\
};
\addlegendentry{Series LC + shunt L}

\addplot[line width=1pt,
    mark=square*,
    mark repeat=30, 
    mark size=1.1pt,
    color=profGreen] table[row sep=crcr]{%
3.341331	-0.943879\\
3.356241	-0.892925\\
3.371150	-0.847574\\
3.386060	-0.806951\\
3.400970	-0.770352\\
3.415880	-0.737209\\
3.430789	-0.707053\\
3.445699	-0.679499\\
3.460609	-0.654223\\
3.475519	-0.630954\\
3.490429	-0.609462\\
3.505338	-0.589552\\
3.520248	-0.571054\\
3.535158	-0.553824\\
3.550068	-0.537735\\
3.564977	-0.522678\\
3.579887	-0.508557\\
3.594797	-0.495287\\
3.609707	-0.482793\\
3.624617	-0.471010\\
3.639526	-0.459877\\
3.654436	-0.449344\\
3.669346	-0.439362\\
3.684256	-0.429889\\
3.699165	-0.420888\\
3.714075	-0.412324\\
3.728985	-0.404166\\
3.743895	-0.396386\\
3.758805	-0.388958\\
3.773714	-0.381859\\
3.788624	-0.375067\\
3.803534	-0.368563\\
3.818444	-0.362329\\
3.833353	-0.356349\\
3.848263	-0.350607\\
3.863173	-0.345089\\
3.878083	-0.339782\\
3.892992	-0.334676\\
3.907902	-0.329757\\
3.922812	-0.325017\\
3.937722	-0.320446\\
3.952632	-0.316035\\
3.967541	-0.311775\\
3.982451	-0.307659\\
3.997361	-0.303680\\
4.012271	-0.299831\\
4.027180	-0.296105\\
4.042090	-0.292498\\
4.057000	-0.289003\\
4.071910	-0.285616\\
4.086820	-0.282330\\
4.101729	-0.279143\\
4.116639	-0.276049\\
4.131549	-0.273044\\
4.146459	-0.270125\\
4.161368	-0.267288\\
4.176278	-0.264530\\
4.191188	-0.261847\\
4.206098	-0.259236\\
4.221008	-0.256695\\
4.235917	-0.254220\\
4.250827	-0.251810\\
4.265737	-0.249461\\
4.280647	-0.247172\\
4.295556	-0.244940\\
4.310466	-0.242762\\
4.325376	-0.240638\\
4.340286	-0.238565\\
4.355195	-0.236541\\
4.370105	-0.234564\\
4.385015	-0.232634\\
4.399925	-0.230747\\
4.414835	-0.228904\\
4.429744	-0.227102\\
4.444654	-0.225339\\
4.459564	-0.223616\\
4.474474	-0.221930\\
4.489383	-0.220280\\
4.504293	-0.218665\\
4.519203	-0.217084\\
4.534113	-0.215535\\
4.549023	-0.214019\\
4.563932	-0.212534\\
4.578842	-0.211078\\
4.593752	-0.209652\\
4.608662	-0.208254\\
4.623571	-0.206883\\
4.638481	-0.205539\\
4.653391	-0.204220\\
4.668301	-0.202927\\
4.683211	-0.201658\\
4.698120	-0.200412\\
4.713030	-0.199190\\
4.727940	-0.197990\\
4.742850	-0.196812\\
4.757759	-0.195655\\
4.772669	-0.194518\\
4.787579	-0.193402\\
4.802489	-0.192306\\
4.817398	-0.191228\\
4.832308	-0.190169\\
4.847218	-0.189128\\
4.862128	-0.188104\\
4.877038	-0.187098\\
4.891947	-0.186108\\
4.906857	-0.185135\\
4.921767	-0.184178\\
4.936677	-0.183236\\
4.951586	-0.182310\\
4.966496	-0.181398\\
4.981406	-0.180501\\
4.996316	-0.179618\\
5.011226	-0.178748\\
5.026135	-0.177892\\
5.041045	-0.177049\\
5.055955	-0.176219\\
5.070865	-0.175402\\
5.085774	-0.174597\\
5.100684	-0.173804\\
5.115594	-0.173023\\
5.130504	-0.172253\\
5.145414	-0.171494\\
5.160323	-0.170746\\
5.175233	-0.170009\\
5.190143	-0.169283\\
5.205053	-0.168567\\
5.219962	-0.167861\\
5.234872	-0.167164\\
5.249782	-0.166478\\
5.264692	-0.165801\\
5.279602	-0.165133\\
5.294511	-0.164474\\
5.309421	-0.163824\\
5.324331	-0.163183\\
5.339241	-0.162551\\
5.354150	-0.161926\\
5.369060	-0.161310\\
5.383970	-0.160702\\
5.398880	-0.160102\\
5.413789	-0.159510\\
5.428699	-0.158925\\
5.443609	-0.158348\\
5.458519	-0.157778\\
5.473429	-0.157215\\
5.488338	-0.156659\\
5.503248	-0.156110\\
5.518158	-0.155568\\
5.533068	-0.155032\\
5.547977	-0.154503\\
5.562887	-0.153980\\
5.577797	-0.153464\\
5.592707	-0.152954\\
5.607617	-0.152450\\
5.622526	-0.151952\\
5.637436	-0.151459\\
5.652346	-0.150973\\
5.667256	-0.150492\\
5.682165	-0.150017\\
5.697075	-0.149547\\
5.711985	-0.149082\\
5.726895	-0.148623\\
5.741805	-0.148169\\
5.756714	-0.147720\\
5.771624	-0.147276\\
5.786534	-0.146837\\
5.801444	-0.146403\\
5.816353	-0.145974\\
5.831263	-0.145549\\
5.846173	-0.145129\\
5.861083	-0.144713\\
5.875992	-0.144302\\
5.890902	-0.143895\\
5.905812	-0.143493\\
5.920722	-0.143095\\
5.935632	-0.142701\\
5.950541	-0.142311\\
5.965451	-0.141925\\
5.980361	-0.141544\\
5.995271	-0.141166\\
6.010180	-0.140792\\
6.025090	-0.140422\\
6.040000	-0.140055\\
};

\addplot[dashed,line width=1pt,color=profGreen] coordinates {
(3.100000, -1.000000)
(3.100000, 1.000000)
};
\node[rotate=90, anchor=south, text=profGreen, font=\sffamily\tiny, fill=none, fill opacity=0.85, text opacity=1]
    at (axis cs:3.00000,-0.6) {``Series LC'' resonance};

\addplot[dashed,line width=1pt,color=profRed] coordinates {
(7.000000, -1.000000)
(7.000000, 1.000000)
};
\node[rotate=90, anchor=south, text=profRed, font=\sffamily\tiny, fill=none, fill opacity=0.85, text opacity=1]
    at (axis cs:6.900000,0.3) {``Series LC + shunt L'' resonance};

\end{axis}
\end{tikzpicture}

%% file: fig_power_sweep_FC.tex
\renewcommand{\sfdefault}{cmbr} %
\newcommand{\ttk}[1]{\footnotesize\textsf{#1}} %

\pgfplotsset{
    every axis/.append style={
        label style={font=\sffamily\footnotesize}, %
        legend style={font=\sffamily\footnotesize}, %
        tick label style={font=\sffamily\footnotesize} %
    }
}

\begin{tikzpicture}
\begin{axis}[%
    width=2.7in, height=2.2in, scale only axis,
    xmin=-10.7, xmax=30.7, ymin=0, ymax=24,
    xlabel={Per-RFC maximum power $P_{\mathsf{RFC}}$ [dBm]}, 
    ylabel={Sum-rate [bit/s/Hz]}, 
    xtick={-10,-5,0,5,10,15,20,25,30},
    ytick={0,3,6,9,12,15,18,21,24},
    axis line style={line width=0.7pt, draw=black!40},
    axis background/.style={fill=white},
    xmajorgrids=true,
    ymajorgrids=true,
    grid style={dashed, line width=0.5pt, draw=black!12},
    legend style={
        at={(0.01,0.987)},
        anchor=north west,
        legend cell align=left,
        align=left,
        fill=white,
        draw=black!40,
        line width=0.7pt,
        font=\sffamily\tiny}
]
\addplot[
    line width=1pt,
    color=black, %
    dashed, %
] table[row sep=crcr]{%
-10.000000	4.665649\\
-5.000000	6.078000\\
0.000000	7.742110\\
5.000000	9.689602\\
10.000000	11.736000\\
15.000000	13.884450\\
20.000000	16.511243\\
25.000000	19.636476\\
30.000000	23.231408\\
};
\addlegendentry{Relaxed optimization with sum-power constraint~\cite{Wu2026Microwave}}

\addplot[line width=1pt,
    mark=*,
    mark size=1.6pt,
    color=red
] table[row sep=crcr]{%
-10.000000	3.761825\\
-5.000000	5.056300\\
0.000000	6.559089\\
5.000000	8.351936\\
10.000000	10.247442\\
15.000000	12.245662\\
20.000000	14.746628\\
25.000000	17.851242\\
30.000000	21.464756\\
};
\addlegendentry{Proposed Algorithm~\ref{alg:fc_bcd}}

\addplot[
    line width=1pt,
    color=profBlue, %
    mark=square*, %
    mark size=1.4pt,
    mark options={
    	solid,
        fill=profBlue, %
        draw=profBlue, %
    }
] table[row sep=crcr]{%
-10.000000	3.484043\\
-5.000000	4.566086\\
0.000000	5.633832\\
5.000000	6.681059\\
10.000000	7.260292\\
15.000000	7.547779\\
20.000000	7.867628\\
25.000000	8.306783\\
30.000000	8.825694\\
};
\addlegendentry{Relaxed optimization after hardware saturation~\eqref{eq:HS}}

\draw[
    black!60,
    line width=0.8pt,
] (axis cs:12.5,9.2) ellipse [
    x radius=1,
    y radius=2.5
];

\node[
    anchor=west,
    align=left,
    font=\sffamily\scriptsize,
    text=black
] at (axis cs:8.5,5) {satisfy per-RFC and\\per-antenna power constraints};

\draw[
    ->,
    black!60,
    line width=0.8pt
]
(axis cs:13.7,13.8) -- (axis cs:8.7,13.8);

\node[
    anchor=east,
    align=right,
    font=\sffamily\scriptsize,
    text=black
] at (axis cs:8.7,13.8) {satisfy a sum-power \\constraint only};

\end{axis}
\end{tikzpicture}

%% file: fig_power_sweep_PC.tex
\renewcommand{\sfdefault}{cmbr} %
\newcommand{\ttk}[1]{\footnotesize\textsf{#1}} %

\pgfplotsset{
    every axis/.append style={
        label style={font=\sffamily\footnotesize}, %
        legend style={font=\sffamily\footnotesize}, %
        tick label style={font=\sffamily\footnotesize} %
    }
}

\begin{tikzpicture}
\begin{axis}[%
    width=2.7in, height=2.2in, scale only axis,
    xmin=-10.7, xmax=30.7, ymin=0, ymax=22,
    xlabel={Per-RFC maximum power $P_{\mathsf{RFC}}$ [dBm]}, 
    ylabel={Sum-rate [bit/s/Hz]}, 
    xtick={-10,-5,0,5,10,15,20,25,30},
    ytick={0,3,6,9,12,15,18,21},
    axis line style={line width=0.7pt, draw=black!40},
    axis background/.style={fill=white},
    xmajorgrids=true,
    ymajorgrids=true,
    grid style={dashed, line width=0.5pt, draw=black!12},
    legend style={
        at={(0.01,0.987)},
        anchor=north west,
        legend cell align=left,
        align=left,
        fill=white,
        draw=black!40,
        line width=0.7pt,
        font=\sffamily\tiny}
]
\addplot[
    line width=1pt,
    color=black, %
    dashed, %
] table[row sep=crcr]{%
-10.000000	3.455642\\
-5.000000	4.831009\\
0.000000	6.461089\\
5.000000	8.339136\\
10.000000	10.551400\\
15.000000	12.924554\\
20.000000	15.496388\\
25.000000	18.354779\\
30.000000	21.524513\\
};
\addlegendentry{Relaxed optimization with sum-power constraint~\cite{Wu2026Microwave}}

\addplot[line width=1pt,
    mark=*,
    mark size=1.6pt,
    color=red
] table[row sep=crcr]{%
-10.000000	2.546593\\
-5.000000	3.709003\\
0.000000	5.136237\\
5.000000	6.832370\\
10.000000	8.862441\\
15.000000	11.088278\\
20.000000	13.396553\\
25.000000	15.992055\\
30.000000	19.068132\\
};
\addlegendentry{Proposed Algorithm~\ref{alg:pc_bcd}}

\addplot[
    line width=1pt,
    color=profBlue, %
    mark=square*, %
    mark size=1.4pt,
    mark options={
    	solid,
        fill=profBlue, %
        draw=profBlue, %
    }
] table[row sep=crcr]{%
-10.000000	2.317161\\
-5.000000	3.366310\\
0.000000	4.439495\\
5.000000	5.596496\\
10.000000	6.850119\\
15.000000	7.756474\\
20.000000	8.602694\\
25.000000	9.261606\\
30.000000	10.066173\\
};\addlegendentry{Relaxed optimization after hardware saturation~\eqref{eq:HS}}

\draw[
    black!60,
    line width=0.8pt,
] (axis cs:12.5,8.5) ellipse [
    x radius=1,
    y radius=2
];

\node[
    anchor=west,
    align=left,
    font=\sffamily\scriptsize,
    text=black
] at (axis cs:8,5) {satisfy per-RFC and\\per-antenna power constraints};

\draw[
    ->,
    black!60,
    line width=0.8pt
]
(axis cs:12,12) -- (axis cs:7,12);

\node[
    anchor=east,
    align=right,
    font=\sffamily\scriptsize,
    text=black
] at (axis cs:7,12) {satisfy a sum-power \\constraint only};

\end{axis}
\end{tikzpicture}

%% file: fig_mapping.tex
\renewcommand{\sfdefault}{cmbr} %
\newcommand{\ttk}[1]{\footnotesize\textsf{#1}} %

\pgfplotsset{
    every axis/.append style={
        label style={font=\sffamily\footnotesize}, %
        legend style={font=\sffamily\footnotesize}, %
        tick label style={font=\sffamily\footnotesize} %
    }
}

\begin{tikzpicture}
\begin{axis}[%
    width=2.7in, height=2.2in, scale only axis,
    xmin=-10.7, xmax=30.7, ymin=1, ymax=25,
    xlabel={Per-RFC maximum power $P_{\mathsf{RFC}}$ [dBm]}, 
    ylabel={Sum-rate [bit/s/Hz]}, 
    xtick={-10,-5,0,5,10,15,20,25,30},
    ytick={0,3,6,9,12,15,18,21,24},
    axis line style={line width=0.7pt, draw=black!40},
    axis background/.style={fill=white},
    xmajorgrids=true,
    ymajorgrids=true,
    grid style={dashed, line width=0.5pt, draw=black!12},
    legend style={
        at={(0.01,0.987)},
        anchor=north west,
        legend cell align=left,
        align=left,
        fill=white,
        draw=black!40,
        line width=0.7pt,
        font=\sffamily\tiny}
]
\addplot[
    line width=1pt,
    mark=diamond*,
    mark size=2pt,
    color=profGray,
] table[row sep=crcr]{%
-10.000000	5.105245\\
-5.000000	6.919952\\
0.000000	8.911933\\
5.000000	11.002126\\
10.000000	13.051703\\
15.000000	15.130354\\
20.000000	17.375717\\
25.000000	19.995173\\
30.000000	23.193149\\
};
\addlegendentry{Fully digital architecture}

\addplot[
    line width=1pt,
    mark=triangle*,
    mark size=1.8pt,
    color=profGray,
    mark options={rotate=90}
] table[row sep=crcr]{%
-10.000000	4.920015\\
-5.000000	6.638448\\
0.000000	8.428801\\
5.000000	9.904241\\
10.000000	11.438234\\
15.000000	13.226409\\
20.000000	14.752746\\
25.000000	16.742507\\
30.000000	17.868906\\
};
\addlegendentry{Hybrid digital-analog architecture}

\addplot[line width=1pt,
    mark=*,
    mark size=1.5pt,
    color=profBlue
] table[row sep=crcr]{%
-10.000000	3.761825\\
-5.000000	5.056300\\
0.000000	6.559089\\
5.000000	8.351936\\
10.000000	10.247442\\
15.000000	12.245662\\
20.000000	14.746628\\
25.000000	17.851242\\
30.000000	21.464756\\
};
\addlegendentry{MiLAC: Ideal optimized $\Fm$ via Alg.~\ref{alg:fc_bcd}}

\addplot[
    line width=1pt,
    mark=+,
    dashed,
    mark size=2.5pt,
    color=red,    
    mark options={
        solid
    }
] table[row sep=crcr]{%
-10.000000	3.761904\\
-5.000000	5.056097\\
0.000000	6.559090\\
5.000000	8.352346\\
10.000000	10.245341\\
15.000000	12.228054\\
20.000000	14.745065\\
25.000000	17.857689\\
30.000000	21.317171\\
};
\addlegendentry{MiLAC: Mapped $\big\{C_{i,j}\big\}$ via Alg.~\ref{alg:phase_refine}}

\addplot[
    line width=1pt,
    mark=square*,
    mark size=1.2pt,
    color=profGreen
] table[row sep=crcr]{%
-10.000000	1.709004\\
-5.000000	2.716939\\
0.000000	3.386590\\
5.000000	4.086596\\
10.000000	4.768031\\
15.000000	5.319450\\
20.000000	5.395752\\
25.000000	5.739187\\
30.000000	6.700379\\
};
\addlegendentry{MiLAC: Directly mapped $\big\{C_{i,j}\big\}$}

\draw[
    ->,
    black!60,
    line width=0.8pt
]
(axis cs:20,3.5) -- (axis cs:20,5);

\node[
    anchor=east,
    align=right,
    font=\sffamily\scriptsize,
    text=black,
    fill=profGreen!20,
    fill opacity=0.55,
    text opacity=1,
    rounded corners=1pt,
    inner xsep=1pt,
    inner ysep=0.35pt
] at (axis cs:30,2.5)
{$\Fm \!\rightarrow\! \{C_{i,j}\}\!\overset{\text{clip}}{\to}\![0.09,6.04]~\mathrm{pF}$};

\draw[
    ->,
    black!60,
    line width=0.8pt
]
(axis cs:18,9.1) -- (axis cs:16,12.1);

\node[
    anchor=east,
    align=right,
    font=\sffamily\scriptsize,
    text=black,
    fill=red!20,
    fill opacity=0.55,
    text opacity=1,
    rounded corners=1pt,
    inner xsep=1pt,
    inner ysep=0.35pt
] at (axis cs:30,8)
{$\Fm\Psim \!\rightarrow\! \{C_{i,j}\}\!\overset{\text{clip}}{\to}\![0.09,6.04]~\mathrm{pF}$};

\end{axis}
\end{tikzpicture}

%% file: fig_mapping_quantized.tex
\renewcommand{\sfdefault}{cmbr} %
\newcommand{\ttk}[1]{\footnotesize\textsf{#1}} %

\pgfplotsset{
    every axis/.append style={
        label style={font=\sffamily\footnotesize}, %
        legend style={font=\sffamily\footnotesize}, %
        tick label style={font=\sffamily\footnotesize} %
    }
}

\begin{tikzpicture}
\begin{axis}[%
    width=2.7in, height=2.2in, scale only axis,
    xmin=0.8, xmax=15.2, ymin=0, ymax=15,
    xlabel={{Quantization bits}}, 
    ylabel={Sum-rate [bit/s/Hz]}, 
    xtick={1,2,3,4,5,6,7,8,9,11,13,15},
    ytick={0,2,4,6,8,10,12,14,16},
    axis line style={line width=0.7pt, draw=black!40},
    axis background/.style={fill=white},
    xmajorgrids=true,
    ymajorgrids=true,
    grid style={dashed, line width=0.5pt, draw=black!12},
    legend style={
        at={(0.99,0.013)},
        anchor=south east,
        legend cell align=left,
        align=left,
        fill=white,
        draw=black!40,
        line width=0.7pt,
        font=\sffamily\tiny}
]

\addplot[
    line width=1pt,
    mark=none,
    dashed,
    color=profOrange
] table[row sep=crcr]{%
1.000000	12.882833892\\
15.000000	12.882833892\\
};
\addlegendentry{{MiLAC: Continuous capacitance tuning}}

\addplot[
    line width=1pt,
    mark=*,
    mark size=1.4pt,
    color=profOrange
] table[row sep=crcr]{%
1.000000	0.024344959\\
3.000000	0.586850007\\
5.000000	1.217430856\\
7.000000	2.584436142\\
9.000000	8.229685560\\
11.000000	11.874463323\\
13.000000	12.750230667\\
15.000000	12.881757678\\
};
\addlegendentry{{MiLAC: Uniformly quantized $\{C_{i,j}\}$}}

\addplot[
    line width=1pt,
    mark=none,
    dashed,
    color=profBlue
] table[row sep=crcr]{%
1.000000	12.972978959\\
15.000000	12.972978959\\
};
\addlegendentry{Hybrid digital-analog: Continuously optimized}

\addplot[
    line width=1pt,
    mark=square*,
    mark size=1.1pt,
    color=profBlue
] table[row sep=crcr]{%
1.000000	6.346975292\\
2.000000	9.467673963\\
3.000000	11.329795078\\
4.000000	12.352912843\\
5.000000	12.747771504\\
6.000000	12.937118368\\
7.000000	12.961758451\\
8.000000	12.971875338\\
};
\addlegendentry{{Hybrid digital-analog: Uniformly quantized phases}}

\addplot[
    line width=1pt,
    mark=none,
    dashed,
    color=profBlue
] table[row sep=crcr]{%
1.000000	8.519060429\\
15.000000	8.519060429\\
};

\addplot[
    line width=1pt,
    mark=square*,
    mark size=1.1pt,
    color=profBlue
] table[row sep=crcr]{%
1.000000	5.476867595\\
2.000000	7.267245979\\
3.000000	8.032047415\\
4.000000	8.328321952\\
5.000000	8.503605007\\
6.000000	8.502658492\\
7.000000	8.507551959\\
8.000000	8.520705315\\
};

\addplot[
    line width=1pt,
    mark=none,
    dashed,
    color=profOrange
] table[row sep=crcr]{%
1.000000	11.585114625\\
15.000000	11.585114625\\
};

\addplot[
    line width=1pt,
    mark=*,
    mark size=1.4pt,
    color=profOrange
] table[row sep=crcr]{%
1.000000	0.055791401\\
3.000000	1.515206495\\
5.000000	1.847656351\\
7.000000	4.988218462\\
9.000000	9.048288120\\
11.000000	10.953455771\\
13.000000	11.496492881\\
15.000000	11.579624202\\
};

\draw[
    black!60,
    line width=0.8pt,
] (axis cs:13.4,13) ellipse [
    x radius=1.6,
    y radius=0.7
];

\draw[
    ->,
    black!60,
    line width=0.8pt
]
(axis cs:12.4,13.5) -- (axis cs:9.5,14.2);

\node[
    anchor=east,
    align=right,
    font=\sffamily\scriptsize,
    text=black
] at (axis cs:9.5,14.2) {Fully connected};

\draw[
    black!60,
    line width=0.8pt,
] (axis cs:12,10) ellipse [
    x radius=0.8,
    y radius=2
];

\draw[
    ->,
    black!60,
    line width=0.8pt
]
(axis cs:12,8) -- (axis cs:12,7);

\node[
    anchor=north,
    align=left,
    font=\sffamily\scriptsize,
    text=black
] at (axis cs:12,7) {Partially connected};

\end{axis}
\end{tikzpicture}